\documentclass{scrartcl}
\KOMAoptions{paper=letter}

\usepackage[fixcref]{group}
\usepackage{mathtools,thmtools}

\colorlet{cola}{Set1-A}
\colorlet{colb}{Set1-B}

\newcommand{\Rc}{\mathcal{R}}
\newcommand{\topc}{T}

\newcommand{\pr}[1]{[\,#1\,]}

\title{The Power of Small Coalitions in Efficient and Strategyproof Social Choice}
\author{Felix Brandt\\
Technical University of Munich}

\begin{document}
\maketitle

\begin{abstract}
We prove that, for at least five alternatives, every responsively efficient and Kelly-strategyproof social choice function (SCF) admits a coalition of at most two voters that, by reporting the same preferences, can guarantee the selection of one of its most preferred alternatives. This bound is tight, requires no symmetry assumptions, and holds even for preferences with at most three indifference classes.
Consequently, no anonymous SCF satisfies both axioms for at least six voters, no equitable SCF does so for at least eight voters, and some coalition of at most six voters can guarantee that only its most preferred alternatives are selected.
For probabilistic social choice, these results entail sweeping impossibilities that
hold when voters know neither their exact utility functions nor the probabilities
with which the selected alternatives are chosen. By contrast, \citet{Hyll80a} assumes
that both are known, and \citet{BBEG16a} assume known probabilities as well as anonymity and neutrality.
When the probabilities are known, the bounds on the sizes of these coalitions drop from two to one and from six to three, even for four alternatives.
\end{abstract}

\section{Introduction}\label{sec:intro}

\emph{Social decision schemes (SDSs)} map a profile of ordinal preferences over some set of alternatives to a lottery over the alternatives.
In a celebrated theorem, \citet{Gibb77a} showed that, for at least three alternatives and strict preferences, random dictatorships are the only SDSs that are ex post efficient and strategyproof. His notion of strategyproofness is very demanding, as an SDS is already deemed manipulable if a voter can obtain more expected utility for \emph{some} utility function that is consistent with his ordinal preferences, no matter how contrived or unlikely this utility function may be. In subsequent work, \citet{Hyll80a} studied \emph{cardinal} SDSs, functions that take complete preferences over lotteries (in the form of expected utility functions) rather than only preferences over alternatives as input. This leads to a weaker notion of strategyproofness and a stronger notion of efficiency.
Hylland's conclusion is even more restrictive: for at least three alternatives, every efficient and strategyproof cardinal SDS is dictatorial. Although never published, Hylland's work has been very influential \citep[see, e.g.,][]{Schu99a,DPS07a,DPS08a,Nand12a,EMMS20a}.

The assumption that voters can identify and submit their complete preferences over lotteries has been criticized as unrealistic \citep[e.g.,][]{Bran17a,ABBB15a,BBEG16a}.
Inspired by earlier work by \citet{PoSc86a} and \citet{BoMo01a}, a more recent stream of research therefore returned to ordinal preferences, but with a much weaker notion of strategyproofness than Gibbard's: an SDS is only deemed manipulable if a voter can obtain more expected utility for \emph{all} utility functions that are consistent with his ordinal preferences. This notion is known as (weak) \emph{\sd-strategyproofness}, where \sd stands for \emph{stochastic dominance}, and \emph{\sd-efficiency} is defined analogously. After a string of negative results \citep[e.g.,][]{ABBH12a,ABB13d,BBS15b,ABBB15a}, this work culminated in a theorem by \citet{BBEG16a}:
when there are at least four alternatives and four voters, no anonymous and neutral SDS satisfies \sd-efficiency and \sd-strategyproofness.
This theorem is of a different nature than those by Gibbard and Hylland. Rather than showing that the outcome is determined by individual voters, chosen at random or fixed in advance, it shows that efficiency and strategyproofness are incompatible with two fairness conditions, and it does not say how power is distributed when these conditions are violated. Moreover, it was left open whether neutrality is required for the theorem and whether efficiency and strategyproofness can be weakened even further \citep[see also][]{BBEG16a,Bran17a,BrLe24a}.

We address all of these questions. To this end, we assume that voters know neither their exact utility functions nor the probabilities with which the selected alternatives are chosen: a manipulation only counts if it is beneficial for all consistent utility functions \emph{and} all lotteries with the given supports.
Under these assumptions, strategyproofness boils down to a notion that is merely based on the supports of lotteries: a voter prefers lottery $p$ to lottery $q$ if and only if he weakly prefers every alternative in the support of $p$ to every alternative in the support of $q$, with at least one strict preference. This notion is equivalent to \emph{Kelly-strategyproofness} \citep{Kell77a} of the \emph{social choice function (SCF)} that returns the supports of these lotteries, i.e., \emph{sets} of alternatives.
Kelly-strategyproofness is one of the weakest notions of strategyproofness considered for SCFs \citep[see, e.g.,][]{Bran11c,BBL21b,BSS19a}. In the terminology of \citet{Li17a}, it only rules out manipulations that obviously dominate truthful reporting when the final alternative is chosen from the selected set by chance (\Cref{sec:sp}).
\sd-efficiency, by contrast, does not change if the probabilities are unknown since whether a lottery is \sd-dominated only depends on its support \citep{BoMo01a,ABB14b}. For our results, we weaken it by only considering improvements by \emph{equal-mass shifts}, which shift the same amount of probability from each of $k$ selected alternatives to $k$ other alternatives. Such an improvement exists if and only if the support violates \emph{responsive efficiency}: some subset $Y$ of the selected alternatives can be replaced with an equally large set $X$ such that every voter can match the elements of $Y$ to weakly preferred elements of~$X$ and some voter can do so with a strict improvement (\Cref{prop:shift}).
Except for \Cref{app:known}, all our proofs only use equal-mass shifts with $k\leq2$. Since both axioms only depend on the supports of lotteries, our main results reduce to set-valued social choice: we study SCFs that satisfy responsive efficiency and Kelly-strategyproofness, which we simply call \emph{efficiency} and \emph{strategyproofness}. Every SDS that is \sd-efficient and \sd-strategyproof induces such an SCF (\Cref{sec:eff}).

\begin{table}[tbp]
\centering\small\setlength{\tabcolsep}{4pt}
\begin{tabular}{lccll}
\toprule
 & $m\geq$ & $n\geq$ & Symmetry & Conclusion\\\midrule
\multicolumn{5}{l}{\emph{Responsive efficiency and Kelly-strategyproofness (utilities and probabilities unknown)}}\\[2pt]
\Cref{thm:pair} & 5 & 1 & -- & nominating coalition of at most 2 voters\\
\Cref{cor:decisive} & 5 & 1 & -- & decisive coalition of at most 6 voters\\
\Cref{cor:equity} & 5 & 8 & equity & impossibility\\
\Cref{cor:anonymity} & 5 & 6 & anonymity & impossibility\\
\Cref{thm:five} & 5 & 5 & anonymity, neutrality & impossibility\\\midrule
\multicolumn{5}{l}{\emph{Ex ante efficiency and Kelly-strategyproofness (only probabilities unknown)}}\\[2pt]
\Cref{thm:dictator} & 4 & 1 & -- & dictator\\\midrule
\multicolumn{5}{l}{\emph{\sd-efficiency and \sd-strategyproofness (only utilities unknown)}}\\[2pt]
\Cref{thm:sd} & 4 & 1 & -- & nominating coalition of 1 voter\\
 & & & & decisive coalition of at most 3 voters\\
\Cref{cor:sd} & 4 & 4 & equity & impossibility\\
\bottomrule
\end{tabular}
\caption{Overview of our results for $m$ alternatives and $n$ voters. All results already hold for trichotomous preferences.}
\label{tab:results}
\end{table}

\paragraph{Results.} \Cref{tab:results} gives an overview of our results. A coalition is \emph{nominating} if, by reporting the same preferences, it can guarantee the selection of one of its most preferred alternatives, and \emph{decisive} if it can guarantee in this way that only its most preferred alternatives are selected. Our main result is that, for $m\geq5$ alternatives, every efficient and strategyproof SCF admits a nominating coalition of at most two voters (\Cref{thm:pair}). This holds for any number of voters and, like all our results, even on the domain of \emph{trichotomous preferences}, i.e., preferences with at most three indifference classes.
The bounds on the number of alternatives and on the size of the coalition are tight.
The proof of \Cref{thm:pair} yields four further results, all of which hold for $m\geq5$. First, no anonymous SCF satisfies efficiency and strategyproofness when $n\geq6$ (\Cref{cor:anonymity}). Again, both bounds are tight.
Second, anonymity can be weakened to \emph{equity} \citep{Pack80a,BHC+21a} when $n\geq8$ (\Cref{cor:equity}). Equity only requires that, for every two voters, some permutation of the voters maps one to the other and leaves every outcome unchanged. Third, every efficient and strategyproof SCF admits a decisive coalition of at most six voters (\Cref{cor:decisive}).
Fourth, all nominating and decisive coalitions can be described by assigning a nonnegative weight to each voter: a coalition is nominating if and only if the total weight of its members is at least one, and decisive if and only if the total weight of the remaining voters is less than one (\Cref{prop:weights}).
For five alternatives, imposing neutrality in addition to anonymity lowers the minimum number of voters required for the impossibility from six to five (\Cref{thm:five}). We give a short direct proof in \Cref{app:five}, which only uses eleven profiles up to relabelings of the alternatives.
When the probabilities are known, power is even more concentrated: for $m\geq4$, every \sd-efficient and \sd-strategyproof SDS admits a \emph{nominator}, i.e., a nominating coalition of a single voter, and a decisive coalition of at most three voters (\Cref{thm:sd}). All of these bounds are tight. As a consequence, the theorem by \citet{BBEG16a} does not require neutrality, and anonymity can be weakened to equity: for $m,n\geq4$, no equitable SDS satisfies \sd-efficiency and \sd-strategyproofness (\Cref{cor:sd}).
Finally, we show that Hylland's conclusion does not require that the probabilities are known: if the voters' utility functions are known and efficiency is strengthened to ex ante efficiency, every efficient and strategyproof SCF is dictatorial for $m\geq4$ (\Cref{thm:dictator}). Again, this bound is tight.

\paragraph{Related work.}
Kelly-strategyproofness is weak enough to admit attractive rules. \citet{Feld79a} showed that the Pareto rule is strategyproof, even when preferences are weak, and several other SCFs, such as the top cycle, the uncovered set, and the support of strict maximal lotteries, are strategyproof when preferences are strict \citep{Bran11c}. When preferences are weak, strict maximal lotteries still satisfy \pc-efficiency---a strengthening of \sd-efficiency---and \st-strategyproofness, which is incomparable yet similar to Kelly-strategyproofness \citep{ABBB15a}.
For weak preferences, Theorem~1 by \citet{MaPa81a} implies that every Pareto-optimal and strategyproof function that selects from all subsets of $A$ and satisfies a weak form of rationalizability admits a nominator. Our \Cref{thm:pair} yields a nominating pair without this condition by strengthening Pareto optimality to efficiency.
\citet{BBL21b} showed that strategyproofness entails a high degree of indecisiveness; for example, every voter is a nominator under Pareto-optimal and strategyproof SCFs that only depend on the anonymized pairwise comparisons of the voters. Their duality between nominating and decisive coalitions is the starting point of \Cref{sec:coalitions}.

For SDSs, the tradeoff between efficiency and strategyproofness has been studied extensively \citep[e.g.,][]{ABBB15a,BBEG16a,Bran17a,BrLe24a}.
Since our notions of efficiency and strategyproofness are weaker than the typical notions in probabilistic social choice, our results imply a number of existing results (albeit for larger numbers of alternatives and voters). For example, \Cref{cor:anonymity} shows that Theorem~1 by \citet{BBEG16a} and its analogue for the stronger axioms of \pc-efficiency and \pc-strategyproofness \citep[][Theorem~5]{ABBB15a} hold without neutrality \citep[see also][]{Bran17a,BrLe24a}. By \Cref{cor:sd}, the former even does so for the original numbers of alternatives and voters. \Cref{cor:anonymity} also answers the question of \citet[][Remark~7]{BBL21b} whether there is an anonymous, \sd-efficient, and strategyproof SCF.
\citet[][Theorem~1]{BBS15b} showed that no anonymous and neutral extension of uniform random dictatorship to weak preferences satisfies \sd-efficiency and \sd-strategyproofness. They left open whether anonymity and neutrality are required. Our results dispense with both assumptions and allow for arbitrary (possibly non-uniform) random dictatorships. Indeed, suppose that an efficient and strategyproof SCF coincides with the support of a random dictatorship on all strict preference profiles. Then, every voter who is chosen as the dictator with positive probability is a nominator by \Cref{lem:duality}, since the remaining voters cannot be decisive. Hence, by \Cref{prop:four}, at most three voters can be chosen with positive probability. Moreover, these voters form a decisive coalition since their complement is not nominating.

\Cref{thm:pair} and \Cref{cor:decisive} can also be compared with Hylland's theorem on cardinal SDSs \citep[][Theorem~2]{Hyll80a}. For given utility functions, ex ante efficiency and strategyproofness imply our axioms,\footnote{Hylland's theorem even holds when a lottery is only deemed inefficient if another lottery makes \emph{all} voters strictly better off. \Cref{thm:pair} does not hold under the corresponding weakening of responsive efficiency (\Cref{rem:pair-tight}). Moreover, \citet[][Section~5.2]{Hyll80a} notes, without giving an explicit proof, that his theorem also holds when there are no indifferences. By contrast, \Cref{thm:dictator} relies on indifferences.} and our results only require one utility function for every trichotomous preference relation rather than the full domain of all utility functions. The price is a weaker conclusion: we obtain a nominating coalition of at most two voters and a decisive coalition of at most six voters instead of a dictator. For large electorates, however, decisive coalitions of constant size are arguably almost as undesirable as dictators. The weaker conclusion is due to our notion of efficiency: as we show in \Cref{app:known}, ex ante efficiency and strategyproofness imply the existence of a dictator even when the probabilities are unknown and the domain only contains one utility function for every trichotomous preference relation, as long as voters prefer their middle class to an even-chance lottery between a most and a least preferred alternative. \Cref{thm:dictator} thus strengthens Corollary~4 by \citet{Schu99a}, which reaches the same conclusion when the probabilities are known and all utility functions are admissible.

It is instructive to contrast our results with two other theorems.
\citet[][Theorem~6]{BrLe24a} showed that every ex post efficient and \sd-strategyproof SDS that only returns uniform lotteries is bidictatorial, i.e., only the most preferred alternatives of at most two fixed voters receive positive probability. When arbitrary lotteries are allowed, ex post efficiency does not entail any such concentration of power, as random serial dictatorship shows, and even \sd-efficiency does not imply bidictatorship. By \Cref{thm:sd}, however, it implies that some coalition of at most three voters is decisive.
\citet{DuSc00a} also allow for arbitrary lotteries with the given supports, but already deem a deviation beneficial if, for all such lotteries, it increases the voter's expected utility for \emph{some} consistent utility function. Every non-imposing SCF that is strategyproof in this stronger sense admits a nominator, even when preferences are strict. Nominators are far less objectionable than decisive coalitions of constant size. In fact, the Pareto rule, for which every voter is a nominator, is strategyproof in this sense \citep{Feld79a}.

\section{Preliminaries}\label{sec:prelim}

Let $A$ be a finite set of $m$ alternatives and $N=\{1,\dots,n\}$ a set of $n$ voters. The preferences of voter~$i$ are given by a \emph{preference relation}~${\succsim_i}$, a complete and transitive binary relation on~$A$. The interpretation of $x\succsim_i y$ is that voter~$i$ considers $x$ at least as good as~$y$. The \emph{strict preference relation}~${\succ_i}$ and the \emph{indifference relation}~${\sim_i}$ are the asymmetric and the symmetric part of~${\succsim_i}$, respectively, and $\Rc$ denotes the set of all preference relations on~$A$. The equivalence classes of~${\sim_i}$ are the \emph{indifference classes} of~${\succsim_i}$. The best and the worst indifference class are called the \emph{top class}, denoted by~$\topc({\succsim_i})$, and the \emph{bottom class}. We use the same notation for preference relations that are not associated with a voter, such as~${\succsim}$ or~${\succsim'}$. When we specify a preference relation, we list its indifference classes from best to worst, separated by vertical bars, and omit set brackets: for instance, $ab\mid c\mid de$ ranks $a$ and $b$ jointly first and $d$ and $e$ jointly last. A preference relation is \emph{trichotomous} if it has at most three indifference classes. All results in this paper also hold when the voters' preferences are restricted to be trichotomous.

A \emph{preference profile} is a tuple $R=({\succsim_1},\dots,{\succsim_n})\in\Rc^N$. The preference relation of voter~$i$ in a profile $R'$ is denoted by~${\succsim'_i}$, and $(R_{-i},{\succsim'_i})$ denotes the profile obtained from $R$ by replacing ${\succsim_i}$ with~${\succsim'_i}$. A \emph{social choice function (SCF)} is a function $f\colon\Rc^N\to2^A\setminus\{\emptyset\}$ that maps every profile to a nonempty set of alternatives.

For a permutation $\pi$ of~$N$, let $R\circ\pi=({\succsim_{\pi(1)}},\dots,{\succsim_{\pi(n)}})$. For a permutation $\sigma$ of~$A$, called a \emph{relabeling}, and a preference relation~${\succsim}$, let ${\succsim^\sigma}$ be the preference relation with $\sigma(x)\succsim^\sigma\sigma(y)$ if and only if $x\succsim y$, and let $\sigma R=({\succsim^\sigma_1},\dots,{\succsim^\sigma_n})$. An SCF $f$ is
\begin{itemize}
\item \emph{anonymous} if $f(R\circ\pi)=f(R)$ for all profiles $R$ and all permutations $\pi$ of~$N$;
\item \emph{neutral} if $f(\sigma R)=\sigma(f(R))$ for all profiles $R$ and all relabelings~$\sigma$.
\end{itemize}
Equity, a weakening of anonymity, is introduced in \Cref{sec:equity}, and a weakening of neutrality in \Cref{app:five}.

An alternative $x$ \emph{Pareto-dominates} an alternative $y$ in a profile $R$ if $x\succsim_i y$ for all $i\in N$ and $x\succ_i y$ for some $i\in N$, and $y$ is \emph{Pareto-optimal} in $R$ if no alternative Pareto-dominates it. An SCF is \emph{Pareto-optimal} if it only selects Pareto-optimal alternatives.

\subsection{Strategyproofness}\label{sec:sp}

We assume that the final alternative is chosen from the set returned by an SCF by means of a lottery. A \emph{lottery} is a function $p\colon A\to[0,1]$ with $\sum_{x\in A}p(x)=1$, and its \emph{support} is the set $\supp(p)=\{x\in A\colon p(x)>0\}$. We write lotteries as convex combinations of alternatives; for instance, $\frac12a+\frac12b$ selects $a$ and $b$ with probability $\frac12$ each. A \emph{utility function} for a preference relation~${\succsim}$ is a function $u\colon A\to\mathbb R$ such that $u(x)\geq u(y)$ if and only if $x\succsim y$, and $u(p)=\sum_{x\in A}p(x)u(x)$ denotes the expected utility of~$p$.

The voters know neither their exact utility functions nor the probabilities.
All they know about a lottery is that its support is the set returned by the SCF. Hence, a deviation is only deemed beneficial if it increases the voter's expected utility for all utility functions for his preference relation \emph{and} all lotteries with the given supports. This can be expressed without referring to utility functions or lotteries. For a preference relation~${\succsim}$ and nonempty sets $X,Y\subseteq A$, we write $X\succ Y$ if $x\succsim y$ for all $x\in X$ and $y\in Y$, and $x\succ y$ for some $x\in X$ and $y\in Y$. This is the strict part of \emph{Kelly's extension} of~${\succsim}$ to sets \citep{Kell77a}, and we also say that $X$ is a \emph{strict Kelly improvement} over $Y$ under~${\succsim}$. It follows from Proposition~5 by \citet{Gard79a} that $X\succ Y$ holds if and only if $u(p)>u(q)$ for all utility functions $u$ for~${\succsim}$ and all lotteries $p$ and $q$ with supports $X$ and~$Y$, respectively \citep[see also][Section 3.2]{BSS19a}. The equivalence even holds for every fixed utility function~$u$, so nothing changes if the voters know their utility functions.

\begin{definition}\label{def:sp}
An SCF $f$ is \emph{strategyproof} if there are no profile $R$, voter~$i$, and preference relation~${\succsim'_i}$ such that $f(R_{-i},{\succsim'_i})\succ_i f(R)$.
\end{definition}

This axiom is known as \emph{Kelly-strategyproofness}.
Since we do not consider other notions of strategyproofness for SCFs, we use the shorter name. It is closely related to the influential notion of obvious dominance due to \citet{Li17a}. A strategy obviously dominates another if the worst possible outcome of the former is at least as good as the best possible outcome of the latter, where chance moves are treated like the moves of other players. Hence, if the reports of the other voters are fixed and the final alternative is drawn from the selected set by a chance move, $f(R_{-i},{\succsim'_i})\succ_i f(R)$ holds if and only if reporting~${\succsim'_i}$ obviously dominates reporting~${\succsim_i}$ for voter~$i$ and not all alternatives in $f(R)\cup f(R_{-i},{\succsim'_i})$ are equally good for him.

We will frequently use the following simple consequence of strategyproofness.

\begin{lemma}\label{lem:toptransfer}
Let $f$ be strategyproof, let $R$ and $R'$ be profiles, and let $C\subseteq A$ with $f(R)\subseteq C$. Then $f(R')\subseteq C$ in each of the following cases.
\begin{itemize}
\item[(T)] $C$ is the top class of~${\succsim'_i}$ for every voter $i$ with ${\succsim'_i}\neq{\succsim_i}$.
\item[(B)] $C$ is the bottom class of~${\succsim_i}$ for every voter $i$ with ${\succsim'_i}\neq{\succsim_i}$.
\end{itemize}
\end{lemma}

\begin{proof}
Let the voters $i$ with ${\succsim'_i}\neq{\succsim_i}$ switch from~${\succsim_i}$ to~${\succsim'_i}$ one at a time, and suppose that the switch of some voter $i$ leads from an outcome $S\subseteq C$ to an outcome $S'\not\subseteq C$. In case~(T), we have $S\succ'_i S'$ since $C$ is the top class of~${\succsim'_i}$, so voter $i$ could manipulate by switching back. In case~(B), we have $S'\succ_i S$ since $C$ is the bottom class of~${\succsim_i}$, so the switch itself is a manipulation.
\end{proof}

\subsection{Efficiency}\label{sec:eff}

As for strategyproofness, we only consider improvements that do not depend on the voters' utility functions. These are captured by \emph{stochastic dominance (\sd)}. For $X\subseteq A$, let $p(X)=\sum_{x\in X}p(x)$. An \emph{upper contour set} of a preference relation~${\succsim}$ is a set of the form $\{y\in A\colon y\succsim z\}$ with $z\in A$. A lottery $p$ \emph{\sd-dominates} a lottery $q$ in a profile $R$ if $p(U)\geq q(U)$ for every upper contour set $U$ of every voter, with strict inequality in at least one case. It is well known that this holds if and only if $p$ is a Pareto improvement over $q$ in terms of expected utility whatever the voters' utility functions are.

In contrast to strategyproofness, it makes no difference for this notion if the probabilities are known: whether a lottery is \sd-dominated only depends on its support \citep{BoMo01a,ABB14b}. Indeed, if $p$ \sd-dominates $q$ in~$R$ and $q'$ is a lottery with the same support as~$q$, then, for sufficiently small $\varepsilon>0$, $q'+\varepsilon(p-q)$ is a lottery that \sd-dominates $q'$ in~$R$. We can therefore call a set $S\subseteq A$ \emph{\sd-efficient} in~$R$ if the lotteries with support $S$ are not \sd-dominated in~$R$, and an SCF $f$ \emph{\sd-efficient} if $f(R)$ is \sd-efficient in~$R$ for every profile~$R$.\footnote{Using Kelly's extension to define efficiency would lead to a much weaker notion. If all voters weakly prefer every alternative in $X$ to every alternative in $Y$ and some of these preferences are strict, then some alternative in $X$ Pareto-dominates some alternative in~$Y$. Hence, every set of Pareto-optimal alternatives would be efficient, and the Pareto rule, which selects all Pareto-optimal alternatives, would satisfy both axioms \citep{Feld79a}.}

We weaken \sd-efficiency by only considering improvements that shift the \emph{same} amount of probability from each of $k$ selected alternatives to $k$ other alternatives. Formally, a lottery $p$ is an \emph{equal-mass shift} of a lottery $q$ if $p=q+\varepsilon(\mathbf 1_X-\mathbf 1_Y)$ for some $\varepsilon>0$ and disjoint nonempty sets $X,Y\subseteq A$ with $|X|=|Y|$, where $\mathbf 1_X$ and $\mathbf 1_Y$ are the indicator functions of $X$ and~$Y$. For every upper contour set~$U$, we then have
\begin{equation}\label{eq:shift}
 p(U)-q(U)=\varepsilon\bigl(|X\cap U|-|Y\cap U|\bigr).
\end{equation}
Hence, whether $p$ \sd-dominates $q$ depends neither on $q$ nor on~$\varepsilon$, but only on the sets $X$ and~$Y$: every upper contour set of every voter has to contain at least as many alternatives in $X$ as in~$Y$, and strictly more in at least one case. In other words, every voter has to weakly prefer his $\ell$th best alternative in $X$ to his $\ell$th best alternative in $Y$ for every $\ell\leq|X|$, with a strict preference in at least one case. This way of comparing sets of the same size is known as the \emph{responsive set extension} \citep[see][]{Roth85a,Boss95a,BBP04a}. It can be stated conveniently by matching the elements of $Y$ to those of~$X$. Matching the $\ell$th best alternatives yields a bijection $\varphi\colon Y\to X$ that maps no alternative to a worse one. Conversely, for every such bijection and every upper contour set $U$ of the voter, $|X\cap U|-|Y\cap U|$ is the number of alternatives $y\in Y\setminus U$ with $\varphi(y)\in U$. Hence, all these differences are nonnegative, and one of them is positive if $\varphi$ maps some alternative to a better one.

\begin{definition}\label{def:re}
A set $S\subseteq A$ is \emph{responsively dominated} in a profile $R$ if there are nonempty sets $X\subseteq A$ and $Y\subseteq S$ with $|X|=|Y|$ such that every voter $i$ has a bijection $\varphi_i\colon Y\to X$ with $\varphi_i(y)\succsim_i y$ for all $y\in Y$, and $\varphi_i(y)\succ_i y$ holds for some $i\in N$ and $y\in Y$. Otherwise, $S$ is \emph{responsively efficient} in~$R$. An SCF $f$ is \emph{efficient} if $f(R)$ is responsively efficient in~$R$ for every profile~$R$.
\end{definition}

We also call a set \emph{efficient} if it is responsively efficient. The bijections may differ among voters, and $X$ may contain alternatives in~$S$. Every set that contains a Pareto-dominated alternative is responsively dominated (let $X$ and $Y$ be singletons). Hence, every efficient SCF is Pareto-optimal. Apart from this, we only use responsive dominance for pairs: we write $\{x,y\}\leftarrow\{z,w\}$ if every voter has a bijection from $\{x,y\}$ to $\{z,w\}$ that weakly improves both elements, strictly for some voter. In this case, no efficient SCF selects both $x$ and~$y$.

\begin{example}\label{ex:re}
Let $A=\{a,b,c,d\}$, and consider the following profile with four voters, where alternatives in the same row of a column are indifferent.
\[
\begin{array}{cccc}
 1 & 1 & 1 & 1\\\midrule
 c & d & c & d\\
 a & b & b & a\\
 bd & ac & ad & bc
\end{array}
\]
Every alternative is Pareto-optimal. Nevertheless, $\{a,b\}\leftarrow\{c,d\}$: the first two voters match $a$ with $c$ and $b$ with~$d$, and the last two voters match $a$ with $d$ and $b$ with~$c$. For every voter, one of the two replacements is a strict improvement and the other one leaves him indifferent. No single bijection works for all voters. Hence, no efficient SCF selects both $a$ and~$b$. In terms of lotteries, every voter prefers $\frac12c+\frac12d$ to $\frac12a+\frac12b$, whatever his utility function is.
\end{example}

The following proposition shows that responsive efficiency captures exactly the equal-mass shifts.

\begin{proposition}\label{prop:shift}
For every profile $R$ and every nonempty set $S\subseteq A$, the following statements are equivalent.
\begin{enumerate}[leftmargin=*,label=\textit{(\roman*)}]
\item $S$ is responsively dominated in~$R$.
\item Every lottery with support $S$ is \sd-dominated in $R$ by an equal-mass shift of itself.
\item Some lottery with support $S$ is \sd-dominated in $R$ by an equal-mass shift of itself.
\end{enumerate}
In particular, every \sd-efficient set is responsively efficient.
\end{proposition}

\begin{proof}
As observed before \Cref{def:re}, nonempty sets $X,Y\subseteq A$ with $|X|=|Y|$ satisfy the condition on the bijections if and only if $|X\cap U|\geq|Y\cap U|$ for every upper contour set $U$ of every voter, with strict inequality in at least one case. Now suppose that $X$ and $Y\subseteq S$ witness~\textit{(i)}. Removing common alternatives from $X$ and $Y$ does not affect the differences $|X\cap U|-|Y\cap U|$, so we may assume that $X$ and $Y$ are disjoint. For every lottery $q$ with support~$S$, the lottery $q+\varepsilon(\mathbf 1_X-\mathbf 1_Y)$ with $\varepsilon=\min_{y\in Y}q(y)$ \sd-dominates $q$ by~\eqref{eq:shift}, which shows~\textit{(ii)}. Clearly, \textit{(ii)} implies~\textit{(iii)}. Finally, if a lottery $q$ with support $S$ is \sd-dominated by $q+\varepsilon(\mathbf 1_X-\mathbf 1_Y)$, then $Y\subseteq S$ since probabilities are nonnegative, and $X$ and $Y$ witness~\textit{(i)} by~\eqref{eq:shift}.
\end{proof}

Responsively efficient sets need not be \sd-efficient because \sd-efficiency also rules out improvements that shift \emph{different} amounts of probability. For example, there is a profile in which $\frac12a+\frac12b$ is \sd-dominated by $\frac14(b+c+d+e)$, which shifts twice as much probability from $a$ as from~$b$, although $\{a,b\}$ is responsively efficient (\Cref{ex:separation}). The two notions coincide if $m\leq4$ or if $m=5$ and $n\leq5$, but not for $m\geq5$ and $n\geq6$ (see \Cref{app:sd}).

By \Cref{prop:shift} and \Cref{sec:sp}, the supports of the lotteries returned by an \sd-efficient and \sd-strategyproof SDS (see \Cref{app:sdproof} for the definition of \sd-strategyproofness) constitute an efficient and strategyproof SCF. Hence, all impossibility results in this paper also hold for such SDSs.

\begin{remark}\label{rem:pairs}
All impossibility results of this paper remain true if only sets $X$ with $|X|\leq2$ are considered in \Cref{def:re}. Equivalently, efficiency can be weakened to the condition that $\frac12x+\frac12y$ is not \sd-dominated by $\frac12x'+\frac12y'$ in $R$ for all profiles $R$ and all (not necessarily distinct) alternatives $x,y\in f(R)$ and $x',y'\in A$. Except for \Cref{app:known}, all our proofs only use this restricted condition, namely for Pareto optimality and for exclusions of pairs $\{x,y\}\leftarrow\{x',y'\}$.
\end{remark}

\begin{remark}\label{rem:certain}
Strategyproofness can be weakened as well: all impossibility results for SCFs in this paper remain true if we only rule out manipulations for which the deviating voter~$i$ is indifferent between all alternatives in $f(R)$ or between all alternatives in $f(R_{-i},{\succsim'_i})$. In other words, his utility is certain before or after the deviation.
\end{remark}

\begin{remark}\label{rem:eu}
The interpretations in this section remain valid if utility functions are replaced by arbitrary preferences over lotteries that respect stochastic dominance, such as those given by rank-dependent utility with a strictly increasing weighting function \citep{Quig82a} or by skew-symmetric bilinear (SSB) utility functions that are strictly increasing in the first argument \citep{Fish82c,Fish84d}.
\end{remark}

\section{Nominating and Decisive Coalitions}\label{sec:coalitions}

In this section, we define nominating and decisive coalitions and collect their basic properties.
Throughout, $f$ denotes an efficient and strategyproof SCF unless stated otherwise.

A \emph{coalition} is a nonempty set $G\subseteq N$. A coalition $G$ is \emph{nominating} if $f(R)\cap\topc({\succsim})\neq\emptyset$ for every profile $R$ and every preference relation~${\succsim}$ such that ${\succsim_i}={\succsim}$ for all $i\in G$. It is \emph{decisive} if, under the same conditions, $f(R)\subseteq\topc({\succsim})$. By convention, the empty set is not nominating. The grand coalition $N$ is decisive since, if all voters report~${\succsim}$, every alternative in $\topc({\succsim})$ Pareto-dominates all other alternatives. Supersets of nominating coalitions are nominating, and decisive coalitions are nominating since $f(R)\neq\emptyset$. The following duality is due to \citet{BBL21b}. We give a proof that also covers trichotomous preferences.

\begin{lemma}[\citealp{BBL21b}]\label{lem:duality}
Let $m\geq3$ and let $f$ be a Pareto-optimal and strategyproof SCF. A set of voters $H$ with $\emptyset\neq H\neq N$ is nominating if and only if $N\setminus H$ is not decisive.
\end{lemma}

\begin{proof}
Let $G=N\setminus H$. If $G$ is decisive, then $H$ is not nominating: if the members of $H$ report $x\mid A\setminus\{x\}$ and the members of $G$ report $y\mid A\setminus\{y\}$ for distinct alternatives $x$ and~$y$, then $f$ selects~$\{y\}$.

Conversely, suppose that $H$ is not nominating. Then there is a profile at which all members of $H$ report the same preference relation~${\succsim}$ and the outcome does not intersect $T=\topc({\succsim})$. Let $x\in T$, and let $y$ be an alternative in the second indifference class of~${\succsim}$, which exists since $T\neq A$. We first show that $G$ can enforce the outcome $\{y\}$ whatever the members of $H$ report. In what follows, voters change their reports one at a time, and $\cdots$ denotes the set of all remaining alternatives.

First, let the members of $G$ switch to $(A\setminus T)\mid T$. By \Cref{lem:toptransfer}~(T), the outcome remains in $A\setminus T$, and hence in the second class of~${\succsim}$ by Pareto optimality. Next, let the members of $H$ switch to $x\mid y\mid\cdots$. After each switch, $x$ Pareto-dominates all other alternatives in~$T$, and $y$ Pareto-dominates all other alternatives in $A\setminus T$, so the outcome is contained in $\{x,y\}$. If it contained~$x$, the switch would be a strict Kelly improvement for the switching voter under~${\succsim}$ since the previous outcome is contained in the second class of~${\succsim}$. Hence, the outcome is~$\{y\}$.

Now let the members of $G$ switch to $y\mid x\mid\cdots$, which preserves the outcome $\{y\}$ by \Cref{lem:toptransfer}~(T). Then let the members of $H$ switch to $(A\setminus\{y\})\mid y$. After each switch, $x$ Pareto-dominates all alternatives other than $x$ and~$y$, so the outcome is contained in $\{x,y\}$. If it contained~$x$, the switch would again be a strict Kelly improvement, now under $x\mid y\mid\cdots$. Hence, the outcome remains~$\{y\}$. Since $\{y\}$ is the bottom class of the members of~$H$, they can now switch to arbitrary reports without changing the outcome by \Cref{lem:toptransfer}~(B).

Finally, for every alternative $z\neq y$, let the members of $H$ report $w\mid z\mid\cdots$ for some $w\notin\{y,z\}$, which exists since $m\geq3$. Then the outcome $\{y\}$ does not intersect their top class, so the same argument shows that $G$ can enforce~$\{z\}$. Hence, $G$ can enforce every singleton. If the members of $G$ report the same preference relation with top class~$T'$, they can thus first enforce $\{z\}$ for some $z\in T'$ and then switch to this preference relation, which keeps the outcome in $T'$ by \Cref{lem:toptransfer}~(T). Therefore, $G$ is decisive.
\end{proof}

Decisive coalitions even control profiles in which their members have different top classes, as long as these top classes share an alternative.

\begin{lemma}\label{lem:topunion}
Let $G$ be a decisive coalition and $R$ a profile such that some alternative lies in $\topc({\succsim_i})$ for every $i\in G$. Then $f(R)\subseteq\bigcup_{i\in G}\topc({\succsim_i})$.
\end{lemma}

\begin{proof}
Suppose that some $x\in f(R)$ does not belong to $\topc({\succsim_i})$ for any $i\in G$, and let $y$ be an alternative in $\topc({\succsim_i})$ for all $i\in G$. First, let the voters outside $G$ switch to $x\mid A\setminus\{x\}$. Then $x$ is still selected since, otherwise, switching back would keep the outcome in $A\setminus\{x\}$ by \Cref{lem:toptransfer}~(B). Next, let the members of $G$ switch one at a time to $y\mid x\mid A\setminus\{x,y\}$, where an empty last class is omitted. After each switch, $y$ Pareto-dominates all alternatives other than $x$ and~$y$. Hence, if a switch removed $x$ from the outcome, the new outcome would be~$\{y\}$, a strict Kelly improvement for the switching voter under his previous report, whose top class contains $y$ but not~$x$. Thus, $x$ is still selected when all members of $G$ report $y\mid x\mid A\setminus\{x,y\}$, which contradicts the decisiveness of~$G$.
\end{proof}

\section{A Nominating Pair}\label{sec:pair}

In this section, we prove our main result. We first show that efficiency and strategyproofness force a singleton outcome at some profile in which four groups of voters report prescribed top classes (\Cref{lem:fourblocks}). A fifth alternative then allows us to translate this outcome into a restriction on nominating coalitions (\Cref{lem:patterns}), which yields an order of the voters by strength (\Cref{lem:order}) and leads to a nominating pair (\Cref{thm:pair}). Throughout this section, $f$ is efficient and strategyproof.

\subsection{Critical Profiles}\label{sec:comparisons}

We consider profiles of the following form. Let $I$, $J$, $K$, and $L$ be pairwise disjoint nonempty sets of voters, called \emph{blocks}, where $I$ and $J$ as well as $K$ and $L$ are called \emph{partners}, and let $D\subseteq A$ be a set of four or five alternatives. The members of each block report the same trichotomous preference relation that has at least two indifference classes on $D$ and ranks all alternatives outside $D$ in its bottom class. All other voters are indifferent between all alternatives in $D$ and prefer them to all other alternatives. When the members of a block change their reports one at a time, we also consider the intermediate profiles, in which they report different preference relations of this kind. In all these profiles, every voter weakly prefers every alternative in $D$ to every alternative outside~$D$, and every member of a block strictly prefers the alternatives in his top class to all alternatives outside~$D$. Hence, by Pareto optimality, $f$ only selects alternatives in~$D$.

We specify such a profile by listing the reports of $I$, $J$, $K$, and $L$ on~$D$ in this order, where strings of letters denote sets of alternatives and a report that is only specified by its top class ranks all other alternatives in a single class. An \emph{index} $t=(a,b,c,d,e\,;I,J,K,L)$ lists the alternatives in $D$ and the blocks in some order such that $I$ and $J$ are partners; if $|D|=4$, the alternative $e$ is omitted here and below. When we consider an index, the letters $a,\dots,e$ and $I,J,K,L$ refer to its entries. For every index~$t$, let
\[
 Q_t=\pr{bc\mid de\mid a,\ ad,\ ac,\ bde}.
\]
In~$Q_t$, we have $\{a,b\}\leftarrow\{c,d\}$: the members of $I$ and $J$ match $a$ with $d$ and $b$ with~$c$, the members of $K$ and $L$ match $a$ with $c$ and $b$ with~$d$, and the members of $I$ strictly prefer $d$ to~$a$. Hence, $f(Q_t)$ contains at most one of $a$ and~$b$. Moreover, if $|D|=5$, then $d$ Pareto-dominates~$e$, so $f(Q_t)\subseteq\{a,b,c,d\}$ in either case.

The following profiles play a central role. A profile of the above form is \emph{critical} if the top classes of two partners partition $D$ into two sets with at least two alternatives each and the top classes of the other two blocks are $\{x,y\}$ and $\{x,z\}$, where $y$ and $z$ are distinct alternatives in one of these sets and $x$ belongs to the other one. We call $x$ the \emph{center} of the critical profile. The next lemma compares two profiles that differ only in the reports of two partners.

\begin{figure}[tbp]
\centering
\begin{tikzpicture}[
  alt/.style={circle,draw,thick,fill=white,inner sep=0pt,minimum size=17pt},
  P/.style={line width=1.6pt,colb},
  PP/.style={line width=1.6pt,cola,dash pattern=on 5pt off 2.5pt},
  rest/.style={line width=1.1pt,black!45},
  lab/.style={font=\small,inner sep=1.5pt},
  switch/.style={-{Stealth[length=6pt]},thick}]
\foreach \i/\s/\name/\outcome in {1/0/$Q$/$z\notin f(Q)$, 2/5.3/$M$/$f(M)=\{x\}$, 3/10.6/$Q'$/$y\notin f(Q')$} {
  \node[alt] (u\i) at (\s,0) {$u$};
  \node[alt] (x\i) at (\s+1.4,0) {$x$};
  \node[alt] (y\i) at (\s+2.8,0.95) {$y$};
  \node[alt] (z\i) at (\s+2.8,-0.95) {$z$};
  \draw[rest] (u\i)--(x\i) (y\i)--(z\i);
  \node at (\s+1.4,-1.6) {\name};
  \node[font=\small] at (\s+1.4,-2.1) {\outcome};
}
\node[alt,fill=black!15] at (x2) {$x$};
\draw[P]  (u1) to[bend left=22] node[lab,above left]{$P$} (y1);
\draw[PP] (x1) -- node[lab,below left]{$P'$} (z1);
\draw[P]  (x2) -- node[lab,above left]{$P$} (y2);
\draw[PP] (x2) -- node[lab,below left]{$P'$} (z2);
\draw[P]  (x3) -- node[lab,above left]{$P$} (y3);
\draw[PP] (u3) to[bend right=22] node[lab,below left]{$P'$} (z3);
\draw[switch] (3.35,0) -- node[above,font=\footnotesize]{$P$ switches} (4.75,0);
\draw[switch] (10.05,0) -- node[above,font=\footnotesize]{$P'$ switches} (8.65,0);
\end{tikzpicture}
\caption{The profiles of \Cref{lem:comparison} for $D=\{u,x,y,z\}$ and $v=u$. Each line connects the two alternatives in the top class of one block. The gray lines are the top classes of the two blocks that do not change their reports. If $z\notin f(Q)$, the switches by $P$ imply that $f(M)\subseteq\{x,y\}$. Similarly, if $y\notin f(Q')$, the switches by $P'$ imply that $f(M)\subseteq\{x,z\}$. Thus, if both exclusions hold, the outcome must lie on both colored edges of~$M$, whose only common endpoint is~$x$.}
\label{fig:comparison}
\end{figure}
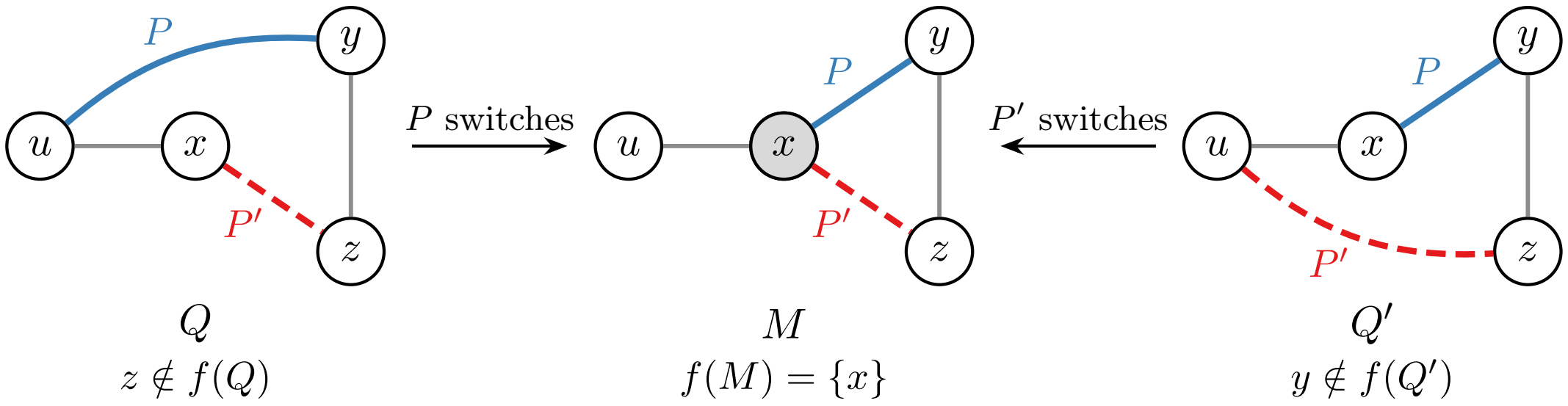

\begin{lemma}\label{lem:comparison}
Let $Q$ and $Q'$ be profiles of the above form that only differ in the reports of two partners $P$ and~$P'$, and let $M$ be the profile that agrees with $Q'$ for the members of $P$ and with $Q$ for all other voters. Let $x$, $y$, $z$, and $u$ be distinct alternatives in $D$ and let $v\in D\setminus\{x,y,z\}$ such that the following conditions hold.
\begin{enumerate}[leftmargin=*,label=\textit{(\roman*)}]
\item The top classes of $P$ and $P'$ are $\{u,y\}$ and $\{x,z\}$ in~$Q$, and $\{x,y\}$ and $\{v,z\}$ in~$Q'$.
\item The top classes of the other two blocks partition $D$ into a set containing $y$ and $z$ and a set containing $x$, $u$, and~$v$, and their members weakly prefer $x$ to $u$ and to~$v$.
\item $f(Q)\subseteq\{u,x,y,z\}$ and $f(Q')\subseteq\{v,x,y,z\}$.
\end{enumerate}
Then $z\in f(Q)$, $y\in f(Q')$, or $f(M)=\{x\}$.
\end{lemma}

By \textit{(i)} and \textit{(ii)}, $M$ is a critical profile with center~$x$. \Cref{fig:comparison} illustrates the lemma for $|D|=4$.

\begin{proof}
Suppose that $z\notin f(Q)$ and $y\notin f(Q')$. Then $f(Q)\subseteq\{u,x,y\}$ by~\textit{(iii)}. Let the members of $P$ switch one at a time to $\{u,x,y\}\mid A\setminus\{u,x,y\}$. By \Cref{lem:toptransfer}~(T), the outcome remains in $\{u,x,y\}$. At the resulting profile, $x$ Pareto-dominates~$u$ since the members of $P'$ strictly prefer $x$ to~$u$ by~\textit{(i)} and all other voters weakly prefer $x$ to~$u$, the members of the other two blocks by~\textit{(ii)}. Hence, the outcome is contained in $\{x,y\}$, and it remains so when the members of $P$ switch to their reports in~$M$, whose top class is $\{x,y\}$, by \Cref{lem:toptransfer}~(T). Thus, $f(M)\subseteq\{x,y\}$.

Similarly, $f(Q')\subseteq\{v,x,z\}$ by~\textit{(iii)}. If the members of $P'$ switch from their reports in $Q'$ to $\{v,x,z\}\mid A\setminus\{v,x,z\}$ and then to their reports in~$M$, the same argument shows that $f(M)\subseteq\{x,z\}$, where $x$ now Pareto-dominates $v$ since the members of $P$ strictly prefer $x$ to $v$ in~$Q'$. Hence, $f(M)=\{x\}$.
\end{proof}

\subsection{Singleton Outcomes}\label{sec:four}

We now show that $f$ selects only the center at some critical profile if $|D|=4$. The same argument yields a consequence for $|D|=5$, which we use in \Cref{sec:anonymity}.

\begin{lemma}\label{lem:fourblocks}
Let $|D|=4$. Then $f$ selects only the center at some critical profile. In other words, for some naming $a,b,c,d$ of the alternatives in~$D$, there is a profile of the above form in which two partners have top classes $\{a,b\}$ and $\{c,d\}$, the other two blocks have top classes $\{a,c\}$ and $\{a,d\}$, and $f$ selects~$\{a\}$.
\end{lemma}

\begin{lemma}\label{lem:reversal}
Let $|D|=5$, and let $t=(a,b,c,d,e\,;I,J,K,L)$ be an index such that $K$ and $L$ are nominating. Then $f(Q_t)$ contains exactly one of $a$ and~$b$, and exchanging the reports of $I$ and $J$ in $Q_t$ leads to a profile at which $f$ selects the other one but not the first.
\end{lemma}

The proofs of both lemmas apply \Cref{lem:comparison} to the comparisons in \Cref{tab:comparisons}. For an index $t=(a,b,c,d,e\,;I,J,K,L)$, let $p_t=1$ if $a\in f(Q_t)$ and $p_t=0$ otherwise, and let $q_t=1$ if $b\in f(Q_t)$ and $q_t=0$ otherwise. As shown above, $p_t+q_t\leq1$ for every index~$t$. Moreover, \Cref{tab:comparisons} defines three indices $\alpha t$, $\beta t$, and $\gamma t$, where $\beta$ and $\gamma$ depend on~$|D|$: the column ``Order'' lists the alternatives in $D$ in the order of the new index, and the column ``Exchange'' indicates the two partners whose positions are exchanged. For example, if $|D|=5$, then $\gamma t=(a,d,c,b,e\,;J,I,K,L)$, so that $I$ reports $ab$ and $J$ reports $cd\mid be\mid a$ in~$Q_{\gamma t}$. Between $Q_t$ and~$Q_{\gamma t}$, the blocks $J$ and $I$ change their top classes from $\{a,d\}$ and $\{b,c\}$ to $\{c,d\}$ and $\{a,b\}$, respectively, so \Cref{lem:comparison} applies with $P=J$, $P'=I$, and $(x,y,z,u,v)=(c,d,b,a,a)$. Hence, if $f$ does not select only the center at the critical profile~$M$, then $b\in f(Q_t)$ or $d\in f(Q_{\gamma t})$. Since $d$ is the second alternative of~$\gamma t$, this means that $q_t+q_{\gamma t}\geq1$.

\begin{table}[tbp]
\centering\small\setlength{\tabcolsep}{4pt}
\begin{tabular}{cclllcll}
\toprule
Map & $|D|$ & Order & Exchange & $Q_{t'}$ & $P,P'$ & $(x,y,z,u,v)$ & Inequality\\\midrule
$\alpha$ & 4, 5 & $cbade$ & $I,J$ & $\pr{cd,\ ab\mid de\mid c,\ ac,\ bde}$ & $I,J$ & $(d,c,a,b,b)$ & $p_t+p_{\alpha t}\geq1$\\
$\beta$ & 4 & $bcda$ & $K,L$ & $\pr{cd\mid a\mid b,\ ab,\ ac,\ bd}$ & $I,J$ & $(d,c,a,b,b)$ & $p_t+q_{\beta t}\geq1$\\
 & 5 & $ceadb$ & $I,J$ & $\pr{cd,\ ae\mid bd\mid c,\ ac,\ bde}$ & $I,J$ & $(d,c,a,b,e)$ & $p_t+p_{\beta t}\geq1$\\
$\gamma$ & 4 & $acbd$ & $K,L$ & $\pr{bc\mid d\mid a,\ ad,\ cd,\ ab}$ & $K,L$ & $(d,c,b,a,a)$ & $q_t+q_{\gamma t}\geq1$\\
 & 5 & $adcbe$ & $I,J$ & $\pr{ab,\ cd\mid be\mid a,\ ac,\ bde}$ & $J,I$ & $(c,d,b,a,a)$ & $q_t+q_{\gamma t}\geq1$\\
\bottomrule
\end{tabular}
\caption{Three comparisons between $Q_t$ and $Q_{t'}$ for $t=(a,b,c,d,e\,;I,J,K,L)$ and $t'\in\{\alpha t,\beta t,\gamma t\}$. The profile $Q_{t'}$ lists the reports of $I$, $J$, $K$, and $L$ in this order, where $e$ is omitted if $|D|=4$. The column $P,P'$ indicates the partners that change their reports. The last column follows from \Cref{lem:comparison} if $f$ does not select only the center at the critical profile~$M$.}
\label{tab:comparisons}
\end{table}

The conditions of \Cref{lem:comparison} hold in every row of \Cref{tab:comparisons}. Condition~\textit{(i)} and the partition in~\textit{(ii)} can be read off directly. Moreover, the two blocks that keep their reports are indifferent between $x$, $u$, and~$v$, except for $I$ in the row of $\gamma$ with $|D|=4$, who reports $bc\mid d\mid a$ and hence strictly prefers $x=d$ to $u=v=a$. Finally, \textit{(iii)} holds since $\{u,x,y,z\}$ and $\{v,x,y,z\}$ consist of the first four alternatives of $t$ and~$t'$, respectively, and $f(Q_{t''})$ only contains the first four alternatives of $t''$ for every index~$t''$.

\begin{proof}[Proof of \Cref{lem:fourblocks,lem:reversal}]
If $|D|=4$, suppose that $f$ does not select only the center at any critical profile, and let $\mathcal T$ be the set of all indices. If $|D|=5$, let $\mathcal T$ be the set of the $2\cdot3!\cdot2=24$ indices that arise from the index of \Cref{lem:reversal} by permuting $a$ and~$c$, permuting $b$, $d$, and~$e$, and possibly exchanging $I$ and~$J$. In this case, the members of $K$ and $L$ report $ac$ and $bde$ in all profiles that we compare. Since $K$ and $L$ are nominating, $f(M)$ then intersects both $\{a,c\}$ and $\{b,d,e\}$ for every critical profile~$M$, so $f$ does not select only the center. In both cases, $\alpha$, $\beta$, and $\gamma$ are permutations of~$\mathcal T$, and all inequalities in \Cref{tab:comparisons} hold for every $t\in\mathcal T$.

Summing the inequalities for $\alpha$ and $\gamma$ over all indices in $\mathcal T$ and using that $p_t+q_t\leq1$, we obtain
\[
|\mathcal T|\leq2\sum_{t\in\mathcal T}p_t\leq2\sum_{t\in\mathcal T}(1-q_t)\leq|\mathcal T|.
\]
Consequently, $p_t+q_t=1$ for every $t\in\mathcal T$, and the inequalities for $\alpha$ and $\gamma$ hold with equality. The same is true for~$\beta$ since the left-hand sides of its inequalities also sum to~$|\mathcal T|$. Hence, $p_{\alpha t}=p_{\gamma t}=1-p_t$ for every $t\in\mathcal T$, whereas $p_{\beta t}=p_t$ if $|D|=4$ and $p_{\beta t}=1-p_t$ if $|D|=5$.

If $|D|=4$, the composition $\beta\gamma$ maps every index $(a,b,c,d\,;I,J,K,L)$ to $(c,b,d,a\,;I,J,K,L)$, and $p_{\beta\gamma t}=1-p_t$ for every $t\in\mathcal T$. Since applying $\beta\gamma$ three times leads back to the original index, we obtain $p_t=1-p_t$, a contradiction. This proves \Cref{lem:fourblocks}. If $|D|=5$, the composition $\gamma\beta\alpha$ maps every index $(a,b,c,d,e\,;I,J,K,L)$ to $(a,d,c,e,b\,;J,I,K,L)$, and $p_{\gamma\beta\alpha t}=1-p_t$ for every $t\in\mathcal T$. Applying $\gamma\beta\alpha$ three times only exchanges $I$ and~$J$, and it complements~$p_t$ as well. Since $p_t+q_t=1$ for every $t\in\mathcal T$, this proves \Cref{lem:reversal}.
\end{proof}

\Cref{lem:fourblocks} implies that efficiency limits the number of disjoint nominating coalitions.

\begin{proposition}\label{prop:four}
Let $m\geq4$. There are no four pairwise disjoint nominating coalitions.
\end{proposition}

\begin{proof}
Suppose that there are four pairwise disjoint nominating coalitions, and apply \Cref{lem:fourblocks} with these coalitions as blocks, paired arbitrarily, and a set $D$ of four alternatives. At the resulting profile, the outcome $\{a\}$ does not intersect the top class $\{c,d\}$ of one of the coalitions, a contradiction.
\end{proof}

\subsection{Pivotal Voters}\label{sec:minority}

We say that a voter $i$ is \emph{pivotal} for a non-nominating set $H$ if $i\notin H$ and $H\cup\{i\}$ is nominating. The next lemma shows that a pivotal voter rules out certain singleton outcomes, provided that there is an alternative that no voter outside $H$ ranks first.

\begin{lemma}\label{lem:minority}
Let $i$ be pivotal for $H$ and let $x,y,z$ be distinct alternatives. Suppose that, in a profile~$R$, every voter outside $H$ has $y$ but not $z$ in his top class and that $y\succ_i x$. Then $f(R)\neq\{x\}$.
\end{lemma}

\begin{proof}
Suppose that $f(R)=\{x\}$. Let $G=N\setminus H$, and consider the preference relations
\[
 {\succsim'}=z\mid x\mid A\setminus\{x,z\}\qquad\text{and}\qquad
 {\succsim''}=y\mid z\mid A\setminus\{y,z\}.
\]
By \Cref{lem:duality}, $G$ is decisive (trivially if $H=\emptyset$). Hence, by \Cref{lem:topunion}, $z$ is not selected as long as every member of $G$ has $y$ but not $z$ in his top class.

First, let the members of $H$ switch to~${\succsim'}$ one at a time. Since $z$ is not selected, the outcome remains $\{x\}$: otherwise, the first voter who changes it could switch back and obtain~$\{x\}$, which is a strict Kelly improvement under~${\succsim'}$ over every other set that does not contain~$z$.

Next, let $i$ switch to~${\succsim''}$. Every member of $G$ still has $y$ but not $z$ in his top class, so $z$ is still not selected. Moreover, $y$ Pareto-dominates every alternative other than $x$, $y$, and~$z$: the members of $H$ are indifferent between them, the members of $G$ rank $y$ first, and $i$ ranks $y$ uniquely first. Hence, the outcome is $\{x\}$, $\{y\}$, or $\{x,y\}$. Since $y\succ_i x$, the last two sets would be strict Kelly improvements for $i$ under~${\succsim_i}$. Hence, the outcome is still $\{x\}$.

Finally, let $i$ switch from~${\succsim''}$ to~${\succsim'}$. Since $\{x\}$ is contained in the bottom class $A\setminus\{y,z\}$ of~${\succsim''}$, the new outcome is contained in $A\setminus\{y,z\}$ by \Cref{lem:toptransfer}~(B). However, all members of the nominating coalition $H\cup\{i\}$ now report~${\succsim'}$, whose top class is~$\{z\}$, a contradiction.
\end{proof}

Combining \Cref{lem:fourblocks,lem:minority}, we obtain the following restriction on pivotal voters.

\begin{lemma}\label{lem:patterns}
Let $m\geq5$, and partition four distinct voters into two pairs. Then it is impossible that each of these voters is pivotal for some set that contains his partner and at least one voter of the other pair, where the sets may differ across voters.
\end{lemma}

\begin{proof}
Suppose otherwise, and apply \Cref{lem:fourblocks} with the four voters as blocks, where partners are paired as given, and a set $D$ of four alternatives. Since $m\geq5$, there is an alternative $z\notin D$. The voter $i$ with top class $\{c,d\}$ is pivotal for a set $H$ that contains his partner and at least one voter of the other pair. Hence, at most one voter of the other pair does not belong to~$H$, and we can choose $y\in\{c,d\}$ such that $y$ belongs to his top class, which is $\{a,c\}$ or $\{a,d\}$. Then every voter outside $H$ has $y$ but not $z$ in his top class since all voters outside the blocks have top class~$D$. Moreover, $y\succ_i a$. Hence, $f$ does not select $\{a\}$ by \Cref{lem:minority}, a contradiction.
\end{proof}

\subsection{Minimal Nominating Coalitions}\label{sec:mainresult}

We now use \Cref{lem:patterns} to compare the voters with each other. A voter $i$ is \emph{at least as strong as} a voter $j$ if replacing $j$ with $i$ preserves nomination, i.e., if, for every set $H\subseteq N\setminus\{i,j\}$ such that $H\cup\{j\}$ is nominating, $H\cup\{i\}$ is nominating as well. In the literature on simple games, this is known as the \emph{desirability relation} \citep{Isbe58a}.

\begin{lemma}\label{lem:order}
Let $m\geq5$. For any two voters, one of them is at least as strong as the other.
\end{lemma}

\begin{proof}
Suppose that neither of the voters $i$ and $j$ is at least as strong as the other. Then there are sets $H,H'\subseteq N\setminus\{i,j\}$ such that $H\cup\{i\}$ and $H'\cup\{j\}$ are nominating, but $H\cup\{j\}$ and $H'\cup\{i\}$ are not. Add the voters in $H\setminus H'$ to $H'\cup\{i\}$ one at a time until the resulting set is nominating. This happens eventually since $H\cup\{i\}$ is nominating. Let $k$ be the last voter added. Similarly, add the voters in $H'\setminus H$ to $H\cup\{j\}$ until the resulting set is nominating, and let $\ell$ be the last voter added. Pair $i$ with $k$ and $j$ with~$\ell$. Then $i$ and $\ell$ are pivotal for sets that contain $H\cup\{j\}$, and $j$ and $k$ are pivotal for sets that contain $H'\cup\{i\}$. Since $k\in H$ and $\ell\in H'$, each of these sets contains the voter's partner and a voter of the other pair, which contradicts \Cref{lem:patterns}.
\end{proof}

If $i$ is at least as strong as~$j$, then $i$ belongs to at least as many nominating coalitions as~$j$, and to strictly more unless $j$ is also at least as strong as~$i$. Hence, by \Cref{lem:order}, we can number the voters \emph{by decreasing strength}, i.e., such that $i$ is at least as strong as $j$ whenever $i<j$. The following lemma shows which pairs are nominating if there is a minimal nominating coalition with three voters.

\begin{lemma}\label{lem:minimal}
Let $m\geq5$, and let $G$ be an inclusion-minimal nominating coalition. Then $|G|\leq3$. Moreover, if $|G|=3$ and a voter $i\notin G$ is at least as strong as some $j\in G$, then $\{i,j\}$ is nominating.
\end{lemma}

\begin{proof}
Every member $i$ of $G$ is pivotal for $G\setminus\{i\}$. If $G$ contained at least four voters, pairing any four of them would contradict \Cref{lem:patterns}.

Now let $G=\{j,k,\ell\}$, let $i\notin G$ be at least as strong as~$j$, and suppose that $\{i,j\}$ is not nominating. Since $\{i,k,\ell\}$ is nominating, $i$ and $j$ are pivotal for $\{k,\ell\}$. If $\{i,k\}$ is not nominating, pair $i$ with $\ell$ and $j$ with~$k$. Then $k$ and $\ell$ are pivotal for $\{j,\ell\}$ and $\{i,k\}$, respectively. If $\{i,k\}$ is nominating, pair $i$ with $k$ and $j$ with~$\ell$. Then $k$ and $\ell$ are pivotal for $\{i,j\}$ and $\{j,k\}$, respectively. In both cases, each of the four sets contains the voter's partner and a voter of the other pair, which contradicts \Cref{lem:patterns}.
\end{proof}

\begin{theorem}\label{thm:pair}
Let $m\geq5$. Every efficient and strategyproof SCF admits a nominating coalition of at most two voters.
\end{theorem}

\begin{proof}
Number the voters by decreasing strength, and suppose that $\{1\}$ is not nominating. By \Cref{lem:duality}, $N\setminus\{1\}$ is decisive and hence contains an inclusion-minimal nominating coalition~$G$. If $G$ has more than two voters, then $\{1,j\}$ is nominating for every $j\in G$ by \Cref{lem:minimal}.
\end{proof}

For $n\geq2$, \Cref{thm:pair} yields a nominating coalition of exactly two voters since supersets of nominating coalitions are nominating. Moreover, restricting an SCF that satisfies both axioms to trichotomous profiles even preserves its nominating coalitions: nomination and decisiveness clearly carry over to the restriction, and a non-nominating coalition remains non-nominating by \Cref{lem:duality} since its complement remains decisive.

\begin{remark}\label{rem:pair-tight}
Both bounds of \Cref{thm:pair} are tight, even for \sd-efficiency. First, a single voter does not suffice: for $m=n=5$, there is an anonymous SCF that satisfies \sd-efficiency and strategyproofness (see \Cref{rem:anon-tight}). If a single voter were nominating, all five voters would be nominating by anonymity, contradicting \Cref{prop:four}. Second, four alternatives do not suffice: for $m=4$ and $n=7$, there is an anonymous and neutral SCF that satisfies \sd-efficiency and strategyproofness and has no nominating coalition with fewer than three voters (see again \Cref{rem:anon-tight}).
Three indifference classes are also necessary. When preferences are restricted to at most two indifference classes, consider the SCF that selects all alternatives that belong to the largest number of top classes (``approval voting''). This SCF is \sd-efficient and strategyproof, but admits no nominating pair when $n\geq5$.
Finally, \Cref{thm:pair} fails if we weaken \sd-efficiency by ruling out only those improvements that make \emph{all} voters strictly better off. For every $m\geq3$ and every $n$, there is an anonymous SCF satisfying this weaker form of \sd-efficiency for which the grand coalition is the only nominating coalition. Moreover, no joint misreport by a coalition yields a strict Kelly improvement for every member.
\end{remark}

\section{Consequences}\label{sec:consequences}

In this section, we derive consequences of \Cref{thm:pair} and of the order of the voters established in \Cref{lem:order}: impossibilities for anonymous and for equitable SCFs, the existence of a small decisive coalition, and a description of all nominating and decisive coalitions in terms of weights.

\subsection{Anonymity}\label{sec:anonymity}

For anonymous SCFs, whether a coalition is nominating only depends on its size. Hence, by \Cref{thm:pair}, every pair of voters is nominating, and \Cref{prop:four} yields an impossibility for $m\geq5$ and $n\geq8$. \Cref{lem:reversal} allows us to improve this to $n\geq6$ since it implies that two disjoint nominating coalitions prevent equal treatment of any two further voters.

\begin{corollary}\label{cor:anonymity}
Let $m\geq5$ and $n\geq6$. There is no anonymous SCF that satisfies efficiency and strategyproofness.
\end{corollary}

\begin{proof}
Suppose that $f$ is such an SCF. Every permutation $\pi$ of $N$ with $f(R\circ\pi)=f(R)$ for all profiles $R$ maps nominating coalitions to nominating coalitions: if the members of $\pi(G)$ report the same preference relation in~$R$, the members of $G$ report this preference relation in $R\circ\pi$. By \Cref{thm:pair} and anonymity, every pair of voters is thus nominating. Since $n\geq6$, we can choose two disjoint pairs $K$ and $L$ and two further voters, who form the blocks $I$ and~$J$. Let $D$ be a set of five alternatives and $t=(a,b,c,d,e\,;I,J,K,L)$ an index. By \Cref{lem:reversal}, exchanging the reports of $I$ and $J$ changes the outcome at~$Q_t$, contradicting anonymity.
\end{proof}

In particular, for $m\geq5$ and $n\geq6$, no anonymous SDS is \sd-efficient and \sd-strategyproof (see \Cref{sec:eff}). In \Cref{app:sdproof}, we use the probabilities to show that this already holds for $m,n\geq4$ (\Cref{cor:sd}). Compared to the impossibility of \citet{BBEG16a}, \Cref{cor:anonymity} does not require neutrality and uses weaker notions of efficiency and strategyproofness, but requires five alternatives and six voters instead of four each. Both bounds are tight in the following sense.

\begin{remark}\label{rem:anon-tight}
For $m=n=5$, there is an anonymous SCF that satisfies \sd-efficiency and strategyproofness. For $m=5$ and $n=4$ as well as for $m=4$ and $n\leq7$, there are even anonymous and neutral SCFs that satisfy these axioms. These SCFs were found by a computer search. By making some voters completely indifferent and ranking some alternatives in the bottom class of every voter, we also obtain anonymous SCFs that satisfy efficiency and strategyproofness for all $m\leq5$ and $n\leq5$ and for all $m\leq4$ and $n\leq7$, where all alternatives are selected if all voters are completely indifferent.
\end{remark}

\subsection{Equity}\label{sec:equity}

Anonymity can be weakened considerably. Following \citet{Pack80a} and \citet{BHC+21a}, we call an SCF $f$ \emph{equitable} if, for all voters $i$ and $j$, there is a permutation $\pi$ of $N$ with $\pi(i)=j$ such that $f(R\circ\pi)=f(R)$ for all profiles~$R$. Every anonymous SCF is equitable, but, for example, an SCF that only depends on the reports of neighboring voters seated around a circle may be equitable without being anonymous.

\begin{corollary}\label{cor:equity}
Let $m\geq5$ and $n\geq8$. There is no equitable SCF that satisfies efficiency and strategyproofness.
\end{corollary}

\begin{proof}
Suppose that $f$ is such an SCF. As in the proof of \Cref{cor:anonymity}, every permutation $\pi$ of $N$ with $f(R\circ\pi)=f(R)$ for all profiles $R$ maps nominating coalitions to nominating coalitions. By equity, all voters therefore belong to the same number of nominating coalitions. Hence, by \Cref{lem:order}, every voter is at least as strong as every other voter. By \Cref{thm:pair}, some pair of voters is nominating, and replacing its members shows that every pair is. Since $n\geq8$, there are four disjoint nominating pairs, contradicting \Cref{prop:four}.
\end{proof}

\subsection{Decisive Coalitions}\label{sec:decisive}

Next, we show that every efficient and strategyproof SCF admits a small decisive coalition. More precisely, the six strongest voters form such a coalition whenever $n\geq6$.

\begin{corollary}\label{cor:decisive}
Let $m\geq5$. Every efficient and strategyproof SCF admits a decisive coalition of at most six voters.
\end{corollary}

\begin{proof}
Since $N$ is decisive, we may assume that $n\geq7$. Number the voters by decreasing strength, and suppose that $\{1,\dots,6\}$ is not decisive. By \Cref{lem:duality}, $\{7,\dots,n\}$ is nominating and thus contains an inclusion-minimal nominating coalition~$G$. We claim that every pair of voters in $\{1,\dots,6\}$ is nominating. If $|G|\leq2$, this follows by replacing the members of $G$ with voters in $\{1,\dots,6\}$. Otherwise, $|G|=3$ and, for $j\in G$, \Cref{lem:minimal} implies that $\{i,j\}$ is nominating for every $i\leq6$. Replacing $j$ with another voter in $\{1,\dots,6\}$ proves the claim. Hence, $\{1,2\}$, $\{3,4\}$, $\{5,6\}$, and $G$ are pairwise disjoint nominating coalitions, contradicting \Cref{prop:four}.
\end{proof}

\begin{remark}\label{rem:decisive-lower}
The bound of \Cref{cor:decisive} cannot be lowered to four: for $m=5$ and $n=6$, there is a neutral SCF that is efficient and strategyproof and for which every pair of voters is nominating. By \Cref{lem:duality}, this SCF has no decisive coalition with fewer than five voters since the complement of any such coalition contains a nominating pair. It was found by a computer search.

\end{remark}

\subsection{Nomination Weights}\label{sec:weights}

Finally, we show that the nominating coalitions are the winning coalitions of a weighted voting game.

\begin{proposition}\label{prop:weights}
Let $m\geq5$. For every efficient and strategyproof SCF, there are nonnegative weights $w_1,\dots,w_n$ such that a coalition $G$ is nominating if and only if $\sum_{i\in G}w_i\geq1$. Moreover, these weights can be chosen such that $w_i>0$ if and only if voter $i$ is pivotal for some set of voters.
\end{proposition}

\begin{proof}
Number the voters by decreasing strength, and let $w(G)=\sum_{i\in G}w_i$. We first show by induction on $|H|$ that, for every coalition~$H$, there are positive weights $w_i$ for $i\in H$ such that a coalition $G\subseteq H$ is nominating if and only if $w(G)\geq1$. This is clear if $|H|=1$. Otherwise, let $i$ be the first and $j$ the last voter in~$H$.

If $\{i,j\}$ is nominating, then so is $\{i,k\}$ for every $k\in H\setminus\{i\}$. We take the weights for $H\setminus\{i\}$ and let $w_i=1$ if $\{i\}$ is nominating, and $w_i=1-\varepsilon$ otherwise, where $\varepsilon\in(0,1)$ is smaller than all other weights.

If $\{i,j\}$ is not nominating, then $j$ does not belong to any nominating coalition in $H$ with at most two voters since $i$ is at least as strong as every other voter in~$H$. Suppose that $j$ belongs to an inclusion-minimal nominating coalition $G\subseteq H$. Then $|G|=3$ by \Cref{lem:minimal}. Moreover, $G=H$, since every voter $k\in H\setminus G$ is at least as strong as~$j$, and $\{k,j\}$ would thus be nominating by \Cref{lem:minimal}. Hence, we can assign weight $\frac13$ to every voter in~$H$. If $j$ does not belong to any such coalition, removing $j$ from a nominating coalition in $H$ leaves a nominating coalition. We therefore take the weights for $H\setminus\{j\}$ and choose $w_j>0$ such that $w(G)+w_j<1$ for every set $G\subseteq H\setminus\{j\}$ that is not nominating.

For $H=N$, we obtain positive weights for all voters. Now set the weights of all voters who are not pivotal for any set to zero. This does not increase the weight of any coalition. Moreover, a nominating coalition remains nominating if these voters are removed, so its weight is still at least~$1$.
\end{proof}

By \Cref{lem:duality}, a coalition $G$ is decisive if and only if $\sum_{i\in N\setminus G}w_i<1$. Since interchanging equally strong voters preserves nomination, we can also replace the weight of each voter with the average weight of all voters who are equally strong. The resulting weights still have the properties of \Cref{prop:weights}, and $w_i\geq w_j$ holds if and only if $i$ is at least as strong as~$j$. Even a voter with weight zero can dictate the outcome when all other voters are completely indifferent, simply by reporting a unique favorite.

\section*{Acknowledgements and AI Use}

{\footnotesize

This material is based on work supported by the Deutsche Forschungsgemeinschaft under grant BR~2312/14-1.
The notion of responsive efficiency was developed in an email discussion with Haris Aziz and Florian Brandl in June 2013.
The question answered in \Cref{cor:anonymity} was first formulated by the author in October 2016. It later appeared as a conjecture in Patrick Lederer's MSc thesis, which was supervised by the author \citep[][Chapter~5]{Lede20a}.

Between September and December 2026, the author guided ChatGPT Astra, Claude Fable, and Claude Opus to develop the results. The first was \Cref{thm:five} with \sd-efficiency for $m\geq5$ and $n\geq6$ in September, followed by the same bounds with responsive efficiency in October. In November, \Cref{thm:five} was proved in full, and \Cref{cor:anonymity} for $m\geq11$ and $n\geq60$. The proofs of \Cref{thm:pair,thm:dictator,thm:sd}, \Cref{cor:anonymity,cor:equity,cor:decisive,cor:sd}, and \Cref{prop:weights} followed in December.
The original write-up was produced by Claude Opus and then edited by the author.
\par}

\appendix

\section{Anonymous and Neutral SCFs}\label{app:five}

\Cref{cor:anonymity} requires six voters. In this appendix, we show that, for anonymous and neutral SCFs, an impossibility already holds for five voters. The proof consists of three short lemmas and only uses eleven profiles up to relabelings of the alternatives.

\begin{theorem}\label{thm:five}
Let $m\geq5$ and $n\geq5$. There is no anonymous and neutral SCF that satisfies efficiency and strategyproofness.
\end{theorem}

\Cref{thm:five} strengthens the impossibility of \citet{BBEG16a} in three respects: it uses Kelly-strategyproofness instead of \sd-strategyproofness, only considers \sd-improvements by equal-mass shifts, and only requires trichotomous instead of arbitrary weak preferences. In exchange, it requires five instead of four alternatives and voters, which is necessary for small electorates: by \Cref{rem:anon-tight}, the axioms of \Cref{thm:five} are compatible for $m=5$ and $n=4$ as well as for $m=4$ and $n\leq7$.

In \Cref{lem:five-pair,lem:five-singleton,lem:five-guarantee}, let $m\geq5$ and $n\geq5$, let $f$ be an anonymous, neutral, efficient, and strategyproof SCF, and let $a$, $b$, $c$, $d$, and $e$ be distinct alternatives. We only specify the reports of five voters on $\{a,b,c,d,e\}$. These voters rank all other alternatives in their bottom classes, and all other voters are indifferent between all alternatives. In all profiles that we consider, some voter is not indifferent between $a$, $b$, $c$, $d$, and~$e$. His most preferred alternatives Pareto-dominate all alternatives outside $\{a,b,c,d,e\}$, so $f$ only selects alternatives in $\{a,b,c,d,e\}$. By anonymity, we identify a profile with the multiset of the five reports, which we write as $\pr{{\succsim_1},\dots,{\succsim_5}}$. Since $a$, $b$, $c$, $d$, and $e$ are arbitrary, each of the following lemmas also holds if these alternatives are permuted.

A relabeling $\sigma$ is a \emph{symmetry} of a profile $R$ if $\sigma R=R\circ\pi$ for some permutation $\pi$ of~$N$, i.e., if $\sigma$ maps $R$ to itself up to a permutation of the voters. In this case, $\sigma(f(R))=f(\sigma R)=f(R\circ\pi)=f(R)$ by neutrality and anonymity. In particular, if $\{x,y\}\leftarrow\{z,w\}$ in $R$ and $\sigma(x)=y$, then $f(R)$ contains either both or neither of $x$ and~$y$, and hence neither of them by efficiency.

For preference relations ${\succsim_1},\dots,{\succsim_4}$ and a set $X\subseteq\{a,b,c,d,e\}$, we say that ${\succsim_1},\dots,{\succsim_4}$ \emph{exclude}~$X$ if $f(\pr{{\succsim_1},\dots,{\succsim_4},{\succsim}})\cap X=\emptyset$ for every preference relation~${\succsim}$. By \Cref{lem:toptransfer}~(B), it suffices to show this for ${\succsim}=X\mid A\setminus X$, whose bottom class is $A\setminus X$. Moreover, by \Cref{lem:toptransfer}~(T), if a voter can obtain an outcome that is contained in his top class by changing his report, then the outcome before the change is also contained in his top class.

\begin{lemma}\label{lem:five-pair}
Let ${\succsim}\in\{e\mid abcd,\ abcd\mid e\}$. Then $ac\mid bde$, $cde\mid b\mid a$, $bce\mid d\mid a$, and~${\succsim}$ exclude~$\{b,d\}$.
\end{lemma}

\begin{proof}
Let $R=\pr{ac\mid bde,\ bd\mid ace,\ cde\mid b\mid a,\ bce\mid d\mid a,\ {\succsim}}$. If the voter who reports $cde\mid b\mid a$ switches to $ade\mid c\mid b$, we obtain the profile
\[
R'=\pr{ac\mid bde,\ bd\mid ace,\ ade\mid c\mid b,\ bce\mid d\mid a,\ {\succsim}}.
\]
The relabeling $(ab)(cd)$ is a symmetry of~$R'$: it interchanges the first two reports as well as the two reports with three indifference classes, and it fixes~${\succsim}$. Moreover, $\{a,b\}\leftarrow\{c,d\}$ in~$R'$: the two voters whose reports have three indifference classes use $a\mapsto d$ and $b\mapsto c$, and each of them strictly improves one of these alternatives, while the other voters use $a\mapsto c$ and $b\mapsto d$. By this symmetry, $f(R')$ contains either both or neither of $a$ and~$b$, and efficiency rules out the former. Hence, $f(R')\subseteq\{c,d,e\}$, which is the top class of $cde\mid b\mid a$, so $f(R)\subseteq\{c,d,e\}$.

Moreover, the relabeling $(bd)$ is a symmetry of~$R$: it interchanges the two reports with three indifference classes and fixes the other three. Since $b\notin f(R)$, we also have $d\notin f(R)$. Since the second report of $R$ is $bd\mid ace$, the four other reports exclude $\{b,d\}$.
\end{proof}

\begin{lemma}\label{lem:five-singleton}
$f(\pr{ac\mid bde,\ d\mid abce,\ cde\mid b\mid a,\ abcd\mid e,\ e\mid c\mid abd})=\{c\}$.
\end{lemma}

\begin{proof}
Let $R$ denote this profile. If the voter who reports $abcd\mid e$ switches to $bcd\mid e\mid a$, then \Cref{lem:five-pair} with $d$ and $e$ interchanged, applied to the reports $ac\mid bde$, $cde\mid b\mid a$, $bcd\mid e\mid a$, and $d\mid abce$, shows that the outcome does not contain~$e$. Hence, it is contained in the top class of $abcd\mid e$, so $e\notin f(R)$.

If the voter who reports $e\mid c\mid abd$ switches to $bce\mid d\mid a$, then \Cref{lem:five-pair} with ${\succsim}=abcd\mid e$ shows that the outcome contains neither $b$ nor~$d$. Moreover, $c$ Pareto-dominates $a$ and $e$ at the resulting profile: every voter weakly prefers $c$ to both, the voter who reports $cde\mid b\mid a$ strictly prefers $c$ to~$a$, and the voter who reports $abcd\mid e$ strictly prefers $c$ to~$e$. Hence, the outcome is~$\{c\}$. Since $e\notin f(R)$, this would be a strict Kelly improvement for the switching voter unless $f(R)=\{c\}$.
\end{proof}

\begin{lemma}\label{lem:five-guarantee}
Let ${\succsim}$ be a preference relation such that $c\in\topc({\succsim})$ and $d\notin\topc({\succsim})$. Then $cde\mid b\mid a$, $abcd\mid e$, $e\mid c\mid abd$, and~${\succsim}$ exclude~$\{d\}$.
\end{lemma}

\begin{proof}
Let $R=\pr{cde\mid b\mid a,\ abcd\mid e,\ e\mid c\mid abd,\ {\succsim},\ d\mid abce}$. If the voter who reports ${\succsim}$ switches to $ac\mid bde$, the outcome is $\{c\}$ by \Cref{lem:five-singleton}, which is contained in $\topc({\succsim})$. Hence, $f(R)\subseteq\topc({\succsim})$, so $d\notin f(R)$.
\end{proof}

\begin{proof}[Proof of \Cref{thm:five}]
Suppose that $f$ is such an SCF, and consider the profile
\[
R=\pr{cde\mid b\mid a,\ abcd\mid e,\ e\mid c\mid abd,\ c\mid d\mid abe,\ abde\mid c}.
\]
By \Cref{lem:five-guarantee} with ${\succsim}=c\mid d\mid abe$, the first four reports exclude~$\{d\}$. By \Cref{lem:five-guarantee} with $c$, $d$, and $e$ replaced by $d$, $e$, and~$c$, respectively, the reports $cde\mid b\mid a$, $abde\mid c$, $c\mid d\mid abe$, and $abcd\mid e$ exclude~$\{e\}$, since $d$ belongs to the top class of $abcd\mid e$ and $e$ does not. Moreover, $d$ Pareto-dominates $a$ and $b$ in~$R$. Hence, $f(R)=\{c\}$. If the voter who reports $c\mid d\mid abe$ switches to $c\mid e\mid abd$, we obtain the profile
\[
R'=\pr{cde\mid b\mid a,\ abcd\mid e,\ e\mid c\mid abd,\ c\mid e\mid abd,\ abde\mid c},
\]
and $f(R')=\{c\}$ by \Cref{lem:toptransfer}~(T). However, the relabeling $(ce)$ is a symmetry of~$R'$, so $e\in f(R')$ as well, a contradiction.
\end{proof}

We conclude this appendix with a remark on the role of neutrality.

\begin{remark}\label{rem:S}
\Cref{thm:five} remains true if neutrality is weakened to the condition that $\sigma(f(R))=f(R)$ for every profile $R$ and every symmetry $\sigma$ of~$R$.
Neutrality cannot be dropped from \Cref{thm:five}: for $m=n=5$, there is an anonymous SCF that is \sd-efficient and strategyproof (\Cref{rem:anon-tight}).
\end{remark}

\section{Ex Ante Efficient SCFs}\label{app:known}

\citet{Hyll80a} assumes that both the voters' utility functions and the probabilities are known. In this appendix, we show that, for $m\geq4$, the latter assumption is not required: ex ante efficiency and strategyproofness imply the existence of a dictator even when the probabilities are unknown. As observed in \Cref{sec:sp}, our notion of strategyproofness does not change if the voters know their utility functions. Hence, only the notion of efficiency has to be adapted.

Given utility functions $u_1,\dots,u_n$ of the voters, a lottery $p$ is an \emph{ex ante improvement} over a lottery $q$ if $u_i(p)\geq u_i(q)$ for all $i\in N$ and $u_i(p)>u_i(q)$ for some $i\in N$. As for \sd-efficiency, whether a lottery admits an ex ante improvement only depends on its support. We consider one utility function for every trichotomous preference relation. To this end, fix some $t$ with $\frac12<t<1$ and assume that every voter assigns utility $1$ to the alternatives in his top class, $0$ to those in his bottom class, and $t$ to all others, where a completely indifferent voter assigns the same utility to all alternatives. Hence, every voter with three indifference classes prefers the alternatives in his middle class to an even-chance lottery between a most preferred and a least preferred alternative. An SCF $f$ on trichotomous preferences is \emph{ex ante efficient} if, for every profile~$R$, the lotteries with support $f(R)$ do not admit an ex ante improvement with respect to these utility functions. It is \emph{dictatorial} if some voter forms a decisive coalition on his own.

Every lottery that \sd-dominates another one is an ex ante improvement over it. Hence, ex ante efficiency implies \sd-efficiency and, by \Cref{prop:shift}, efficiency, so all results of \Cref{sec:coalitions,sec:pair} apply. Apart from Pareto optimality, we only use the following consequence of ex ante efficiency: if $x,y\in f(R)$, then no alternative $z$ is an ex ante improvement over $\frac12x+\frac12y$. Otherwise, shifting the same small amount of probability from $x$ and from $y$ to $z$ would be an ex ante improvement over a lottery with support~$f(R)$. In what follows, voters change their reports one at a time, and $\cdots$ denotes the set of all remaining alternatives.

\begin{theorem}\label{thm:dictator}
Let $m\geq4$. Every ex ante efficient and strategyproof SCF on trichotomous preferences is dictatorial.
\end{theorem}

\begin{proof}
Let $f$ be an ex ante efficient and strategyproof SCF, and let $a$, $b$, $c$, and $d$ be distinct alternatives. For two disjoint coalitions $G$ and~$G'$, let $R$ be the profile in which the members of $G$ report $a\mid c\mid\cdots$, the members of $G'$ report $b\mid c\mid\cdots$, and all other voters report $abc\mid\cdots$. Since $t>\frac12$, $c$ is an ex ante improvement over $\frac12a+\frac12b$, so $f(R)$ does not contain both $a$ and~$b$. In particular, $G$ and $G'$ are not both nominating.

We now show that $G$ or $G'$ is nominating if $G\cup G'$ is. Suppose otherwise. Since $c$ Pareto-dominates all alternatives other than $a$, $b$, and~$c$ in~$R$, we have $f(R)\subseteq\{a,c\}$ or $f(R)\subseteq\{b,c\}$. Since $G$ and $G'$ play identical roles, we may assume the latter. Let the members of $G'$ switch to $bc\mid\cdots$. The outcome remains in $\{b,c\}$ by \Cref{lem:toptransfer}~(T), and it is $\{c\}$ after the last switch since $c$ then Pareto-dominates~$b$. Since $G'$ is not nominating but $G\cup G'$ is, adding the members of $G$ to $G'$ one at a time yields a set $H\supseteq G'$ and a voter $i\in G$ who is pivotal for~$H$. Every voter outside $H$ has $a$ but not $d$ in his top class, and $a\succ_i c$. Hence, the outcome is not $\{c\}$ by \Cref{lem:minority}, a contradiction.

Since $N$ is nominating, splitting off one voter at a time shows that $\{i\}$ is nominating for some voter~$i$. If $n=1$, he is a dictator since $N$ is decisive. Otherwise, $N\setminus\{i\}$ is not nominating since it is disjoint from the nominating coalition~$\{i\}$, so $\{i\}$ is decisive by \Cref{lem:duality}.
\end{proof}

The bound on $m$ is tight. Moreover, \Cref{thm:dictator} extends to SCFs that depend on the voters' utility functions rather than only on their preferences. Let $\mathcal U$ be a set of utility functions that contains the utility functions considered above, for example the set of all utility functions, and let $f$ be a function that maps every profile in $\mathcal U^N$ to a nonempty set of alternatives and that is ex ante efficient and strategyproof with respect to the reported utility functions. By \Cref{thm:dictator}, the restriction of $f$ to the utility functions considered above has a dictator~$i$. He is also a dictator on~$\mathcal U^N$. To see this, let $u\in\mathcal U^N$, let $x$ be a most preferred alternative of voter $i$ according to~$u_i$, and consider the profile in which voter $i$ reports $x\mid\cdots$ and all other voters report $A\setminus\{x\}\mid x$. The outcome is $\{x\}$, and it remains $\{x\}$ when the other voters switch to their utility functions in $u$ by \Cref{lem:toptransfer}~(B). When voter $i$ switches to $u_i$ as well, the outcome remains in his top class by \Cref{lem:toptransfer}~(T). Thus, for $m\geq4$, we recover the dictatorship conclusion of \citet[][Theorem~2]{Hyll80a} for cardinal SDSs, since strategyproofness in terms of expected utility implies Kelly-strategyproofness of the supports.

\section{\sd-Efficient SDSs}\label{app:sdproof}

In this appendix, we show that stronger conclusions hold when the probabilities are known. An \emph{SDS} $f$ maps every profile $R$ to a lottery~$f(R)$. It is \emph{\sd-strategyproof} if there are no profile $R$, voter~$i$, and preference relation~${\succsim'_i}$ such that the lotteries $q=f(R)$ and $p=f(R_{-i},{\succsim'_i})$ satisfy $p(U)\geq q(U)$ for every upper contour set $U$ of~${\succsim_i}$, with strict inequality in at least one case. By \Cref{prop:shift} and \Cref{sec:sp}, the supports of the lotteries returned by an \sd-efficient and \sd-strategyproof SDS constitute an efficient and strategyproof SCF. We can thus apply the previous lemmas, and we call a coalition nominating or decisive for the SDS if it is for this SCF. A \emph{nominator} is a voter who forms a nominating coalition on his own. Equity is defined as for SCFs (see \Cref{sec:equity}).

\begin{theorem}\label{thm:sd}
Let $m\geq4$. Every \sd-efficient and \sd-strategyproof SDS admits a nominator and a decisive coalition of at most three voters.
\end{theorem}

\begin{corollary}\label{cor:sd}
Let $m,n\geq4$. There is no equitable SDS that is \sd-efficient and \sd-strategyproof.
\end{corollary}

\begin{proof}
Suppose that $f$ is such an SDS. By \Cref{thm:sd}, some voter is a nominator. As in the proof of \Cref{cor:anonymity}, every permutation $\pi$ of $N$ with $f(R\circ\pi)=f(R)$ for all profiles $R$ maps nominating coalitions to nominating coalitions. By equity, every voter is thus a nominator. Since $n\geq4$, this contradicts \Cref{prop:four}.
\end{proof}

Since every anonymous SDS is equitable, the theorem by \citet{BBEG16a} does not require neutrality.

\begin{remark}\label{rem:sd-tight}
All bounds of \Cref{thm:sd} are tight. First, two voters do not suffice for a decisive coalition: for $m,n\geq3$, choose one of the serial dictatorships with the voter orders $1,2,3,4,\dots,n$, $2,1,3,4,\dots,n$, and $3,1,2,4,\dots,n$ uniformly at random. This SDS is \sd-efficient and \sd-strategyproof, and each of the first three voters is a nominator and thus belongs to every decisive coalition. Second, three alternatives do not suffice for either statement. For $m=3$, random serial dictatorship is \sd-efficient and \sd-strategyproof \citep[see][]{ABBB15a}, but every voter is a nominator, so only the grand coalition is decisive. Moreover, for $m=3$ and $n=4$, a computer search found an \sd-efficient and \sd-strategyproof SDS without a nominator.
\end{remark}

In the remainder of this appendix, we prove \Cref{thm:sd}. Let $f$ be an \sd-efficient and \sd-strategyproof SDS. As before, $\cdots$ denotes the set of all remaining alternatives. The first lemma shows that an alternative receives positive probability if two coalitions that are nominating only together have it in common.

\begin{lemma}\label{lem:common}
Let $m\geq4$, and let $G$ and $H$ be disjoint coalitions such that $G\cup H$ is nominating, but neither $G$ nor $H$ is. Let $a$, $b$, and $c$ be distinct alternatives, and let $R$ be a profile in which every member of $G$ has top class $\{a,c\}$ and every member of $H$ has top class $\{b,c\}$ and weakly prefers $a$ to all alternatives other than $b$ and~$c$. Then $c$ has positive probability in~$f(R)$.
\end{lemma}

\begin{proof}
Suppose that $c$ has probability $0$ in~$f(R)$. By \Cref{lem:toptransfer}~(T), this remains true when the voters outside $G\cup H$ switch to $(A\setminus\{c\})\mid c$. Then $a$ Pareto-dominates all alternatives other than $a$, $b$, and~$c$, so only $a$ and $b$ have positive probability. Again by \Cref{lem:toptransfer}~(T), this remains true when these voters switch to $ab\mid\cdots$. We may thus assume that they report $ab\mid\cdots$ in~$R$. Let $d\notin\{a,b,c\}$, and consider the following profiles, which only differ in the reports of $G$ and~$H$. Here, $ac$ and $bc$ stand for the reports of the members of $G$ and $H$ in~$R$, respectively.
\[
\begin{array}{cccccc}
 & R & Y & Q & W & Z\\\midrule
 G & ac & ac & c\mid ad\mid\cdots & c\mid ad\mid\cdots & c\mid ad\mid\cdots\\
 H & bc & b\mid c\mid\cdots & b\mid c\mid\cdots & bc & c\mid bd\mid\cdots
\end{array}
\]
In these profiles, and whenever the members of $G$ or $H$ switch between them one at a time, $c$ Pareto-dominates all alternatives other than $a$, $b$, and~$c$. Hence, we can write the lotteries as triples of the probabilities of $a$, $b$, and~$c$. Let $f(R)=(r,1-r,0)$. When a member of $H$ switches from his report in $R$ to $b\mid c\mid\cdots$, the probability of $a$ does not decrease, and the probability of $b$ increases unless the lottery remains the same. Otherwise, the switch itself or switching back would be a manipulation.

From $R$ to~$Y$, the probability of $a$ does not decrease. Hence, the probability of $b$ does not increase, and $f(Y)=f(R)$. From $Y$ to~$Q$, all voters outside $G$ have $b$ but not $c$ in their top classes. Since they form a decisive coalition by \Cref{lem:duality}, $c$ has probability $0$ by \Cref{lem:topunion}. The probability of $a$ then remains the same since, otherwise, a member of $G$ could manipulate by switching from $ac$ to $c\mid ad\mid\cdots$ or back. Hence, $f(Q)=f(Y)=f(R)$. The probability of $b$ does not decrease from $R$ to~$W$, and it increases from $W$ to $Q$ unless $f(W)=f(Q)$. Hence, $f(W)=(r,1-r,0)$. From $W$ to~$Z$, the probability of $a$ does not decrease, so $a$ has probability at least $r$ in~$Z$. The same argument with $G$ and $H$ as well as $a$ and $b$ interchanged starts from the same profile~$R$ and leads to the same profile~$Z$, so $b$ has probability at least $1-r$ in~$Z$. Hence, $c$ has probability $0$ in~$Z$.

By \Cref{lem:toptransfer}~(T), this remains true when the voters outside $G\cup H$ switch to \mbox{$(A\setminus\{c\})\mid c$}. Now $d$ Pareto-dominates all alternatives other than $c$ and~$d$, so $d$ is chosen with probability~$1$. Finally, let the members of $G\cup H$ switch to $c\mid d\mid\cdots$ one at a time. Still, only $c$ and $d$ can have positive probability, and $c$ has probability $0$ since the first switch that changes this would be a manipulation. This contradicts the assumption that $G\cup H$ is nominating.
\end{proof}

Together with \Cref{lem:fourblocks}, we obtain the following restriction on nominating coalitions.

\begin{lemma}\label{lem:pairs}
Let $m\geq4$, and group four pairwise disjoint coalitions into two pairs. Then it is impossible that each of these coalitions is nominating or forms a nominating coalition together with a non-nominating coalition of the other pair.
\end{lemma}

\begin{proof}
Suppose otherwise, and apply \Cref{lem:fourblocks} with the four coalitions as blocks, where partners are paired as given, and a set $D$ of four alternatives. At the resulting profile, $a$ has probability~$1$. Hence, the coalition $H$ with top class $\{c,d\}$ is not nominating, and there is a non-nominating coalition $G$ of the other pair such that $G\cup H$ is nominating. By symmetry, we may assume that $G$ has top class~$\{a,c\}$. The proof of \Cref{lem:fourblocks} shows that the profile can be chosen as the profile $M$ of \Cref{lem:comparison} for some row of \Cref{tab:comparisons}. Hence, the members of $H$ weakly prefer $a$ to $b$ by condition~\textit{(ii)}, and they rank all alternatives outside $D$ last. By \Cref{lem:common}, with $d$ in the role of~$b$, $c$ has positive probability, a contradiction.
\end{proof}

The last lemma only requires Pareto optimality instead of \sd-efficiency and already holds for $m\geq3$.

\begin{lemma}\label{lem:three}
If $N$ is partitioned into three coalitions, at least one of them is nominating.
\end{lemma}

\begin{proof}
Suppose that $N$ is partitioned into $I$, $J$, and~$K$, none of which is nominating. By \Cref{lem:duality}, the union of any two of them is decisive. Let $a$, $b$, and $c$ be distinct alternatives, and consider the following profiles.
\[
\begin{array}{ccccc}
 & C & P & P' & C'\\\midrule
 I & a\mid b\mid\cdots & ab\mid\cdots & ab\mid\cdots & b\mid a\mid\cdots\\
 J & c\mid a\mid\cdots & c\mid a\mid\cdots & a\mid c\mid\cdots & a\mid c\mid\cdots\\
 K & b\mid c\mid\cdots & b\mid c\mid\cdots & c\mid b\mid\cdots & c\mid b\mid\cdots
\end{array}
\]
In these profiles and between them, only $a$, $b$, and $c$ can have positive probability since $c$ Pareto-dominates all other alternatives. From $P$ to~$P'$, first let the members of $J$ and then those of $K$ switch. Until the members of $K$ switch, all members of $I\cup K$ have $b$ but not $c$ in their top classes. Once the members of $J$ have switched, all members of $I\cup J$ have $a$ but not $c$ in their top classes. Hence, $c$ always has probability $0$ by \Cref{lem:topunion}. The lottery then remains the same since every switching voter has the same strict preference between $a$ and $b$ before and after the switch. Let $t$ be the probability of $a$ in $f(P)=f(P')$.

When the members of $I$ switch from $ab\mid\cdots$ to $a\mid b\mid\cdots$, neither the probability of $c$ nor that of $a$ decreases since, otherwise, the switch itself or switching back would be a manipulation. Hence, $a$ has probability at least $t$ in~$C$. Similarly, $b$ has probability at least $1-t$ in~$C'$. Thus, the probabilities of the favorite alternatives of the members of $I$ in $C$ and $C'$ sum to at least~$1$. By symmetry, the same is true for $J$ and~$K$: replacing $I$, $J$, $K$ with $J$, $K$, $I$ and $a$, $b$, $c$ with $c$, $a$, $b$ leaves $C$ and $C'$ unchanged. Since the three coalitions have different favorites in $C$ as well as in~$C'$, the probabilities of $a$, $b$, and $c$ in these two profiles sum to at least $3$ rather than~$2$, a contradiction.
\end{proof}

\begin{proof}[Proof of \Cref{thm:sd}]
Suppose that there is no nominator, and let $G$ be an inclusion-minimal nominating coalition. Partition $G$ into two coalitions $G_1$ and~$G_2$, which are not nominating. Then $G\neq N$ since, otherwise, $G_2$ would be decisive by \Cref{lem:duality}. By \Cref{lem:three}, $N\setminus G$ is thus nominating and contains an inclusion-minimal nominating coalition~$H$. Partition $H$ into two coalitions $H_1$ and~$H_2$, which are not nominating either. Pairing $G_1$ with $H_1$ and $G_2$ with $H_2$ contradicts \Cref{lem:pairs}.

Now let $S$ be the set of all nominators. By \Cref{prop:four}, $|S|\leq3$, so we may assume that $S$ is not decisive. By \Cref{lem:duality}, $N\setminus S$ is nominating and thus contains an inclusion-minimal nominating coalition~$G$, which has at least two members. Let $i\in S$ and $j\in G$. We show that $\{i,j\}$ is decisive. Otherwise, $N\setminus\{i,j\}$ contains an inclusion-minimal nominating coalition~$H$. If $G$ and $H$ are disjoint, pair $\{i\}$ with $\{j\}$ and $H$ with $G\setminus\{j\}$. Then $\{i\}$ and $H$ are nominating, whereas $\{j\}$ and $G\setminus\{j\}$ are not, but their union $G$ is. If $G$ and $H$ intersect, pair $\{i\}$ with $G\cap H$ and $G\setminus H$ with $H\setminus G$. By minimality, the last three sets are nonempty and not nominating, but the unions $G$ and $H$ of $G\cap H$ with $G\setminus H$ and $H\setminus G$ are. Both cases contradict \Cref{lem:pairs}.
\end{proof}

\section{Responsive Efficiency and \sd-Efficiency}\label{app:sd}

By \Cref{prop:shift}, every \sd-efficient set is efficient. In this appendix, we show that the converse holds if $m\leq4$ or if $m=5$ and $n\leq5$, but not for $m\geq5$ and $n\geq6$. For $v\in\mathbb R^A$ and $U\subseteq A$, let $v(U)=\sum_{x\in U}v_x$. As observed in \Cref{sec:eff}, sets $X$ and $Y\subseteq S$ with $|X|=|Y|$ witness that $S$ is responsively dominated if and only if $v=\mathbf 1_X-\mathbf 1_Y$ satisfies $v(U)\geq0$ for every upper contour set $U$ of every voter, with strict inequality in at least one case. Similarly, a lottery $q$ is \sd-dominated if and only if there is an \emph{improving direction} for~$q$, i.e., a vector $v$ with $v(A)=0$ and $v_x\geq0$ for all $x\notin\supp(q)$ such that $v(U)\geq0$ for every upper contour set $U$ of every voter, with strict inequality in at least one case. (If $p$ \sd-dominates $q$, then $p-q$ is an improving direction; conversely, if $v$ is an improving direction, then $q+\varepsilon v$ \sd-dominates $q$ for small $\varepsilon>0$.)

\begin{example}\label{ex:separation}
Let $A=\{a,b,c,d,e\}$, and consider the following profile with six voters, where alternatives in the same row of a column are indifferent.
\[
\begin{array}{cccccc}
 1 & 1 & 1 & 1 & 1 & 1\\\midrule
 c & ade & bd & ace & be & acd\\
 b & bc & ace & bd & acd & be\\
 ade
\end{array}
\]
Let $v$ be a vector with $v(A)=0$ and $v(U)\geq0$ for every upper contour set $U$ of every voter. The upper contour sets $\{b,c\}$ and $\{a,d,e\}$, $\{b,d\}$ and $\{a,c,e\}$, as well as $\{b,e\}$ and $\{a,c,d\}$ are complementary, so $v_b+v_c=v_b+v_d=v_b+v_e=0$. Together with $v(A)=0$ and $v_c\geq0$, which holds since $\{c\}$ is an upper contour set of the first voter, this implies that $v=t\cdot(-2,-1,1,1,1)$ for some $t\geq0$, in the coordinates $(a,b,c,d,e)$. For $t=\nicefrac14$, $v$ is the difference between the lotteries $p=\frac14(b+c+d+e)$ and $q=\frac12(a+b)$, and $v(U)=0$ for every upper contour set except $\{c\}$, for which $v(\{c\})>0$. Hence, $p$ \sd-dominates $q$, and the set $\{a,b\}$ is not \sd-efficient. However, no subset of $A$ is responsively dominated: a vector of the form $\mathbf 1_X-\mathbf 1_Y$ has entries in $\{-1,0,1\}$, so $t=1$ by the coordinate of~$c$, but then the coordinate of $a$ would be~$-2$. In particular, $\{a,b\}$ is efficient. Adding alternatives to the bottom class of every voter and adding voters who are indifferent between all alternatives preserves both properties: a responsive improvement of a subset of $\{a,b\}$ cannot use an added alternative since one of the disjoint upper contour sets $\{b,c\}$ and $\{a,d,e\}$ would then lose an element. Hence, the two notions differ for all $m\geq5$ and $n\geq6$.
\end{example}

In all other cases with at most five alternatives, the two notions coincide.

\begin{proposition}\label{prop:equiv}
If $m\leq4$ or if $m=5$ and $n\leq5$, every efficient set is \sd-efficient.
\end{proposition}

\begin{proof}
Suppose $m\leq5$ and a lottery $q$ with efficient support is \sd-dominated. We show that $m=5$ and $n\geq6$.

Choose an improving direction $v$ for $q$ with as few nonzero coordinates as possible. Call the alternatives with $v_x<0$ \emph{donors} and those with $v_x>0$ \emph{recipients}. We may discard the other alternatives from $A$ and from all upper contour sets, since they contribute nothing to the sums.

\emph{Every exchange is blocked.} Choose nonempty sets $D$ of donors and $E$ of recipients with $|D|=|E|$. Consider the exchange $w=\mathbf 1_E-\mathbf 1_D$. We claim that $w(U)<0$ for some upper contour set $U$. Otherwise, strict inequality $w(U)>0$ for even one such set would give a responsive improvement, since every donor belongs to $\supp(q)$. Thus $w$ would vanish on all upper contour sets. Take $\varepsilon=\min_{x\in D\cup E}|v_x|$. Then $v-\varepsilon w$ has the same contour sums as $v$, and no coordinate changes sign except by becoming zero. This gives an improving direction with fewer nonzero coordinates, a contradiction.

From now on, we only use that $v(U)\geq0$ for every upper contour set~$U$, that every exchange is blocked, and that the upper contour sets of each voter form a chain. We may assume that there are at most as many donors as recipients. Otherwise, we replace $v$ by $-v$ and every upper contour set $U$ by $A\setminus U$. This interchanges donors and recipients, the sets of each voter still form a chain, and the other two properties are preserved since
\[
 (-v)(A\setminus U)=v(U)\qquad\text{and}\qquad (-w)(A\setminus U)=w(U),
\]
where the exchanges for $-v$ are exactly the negatives of the exchanges for~$v$.

\emph{Counting donors and recipients.} Since $v(U)\geq0$, every upper contour set that contains a donor contains a recipient, and every upper contour set that contains all donors contains all recipients. Hence, if there is only one donor, no exchange is blocked, and if there are two donors and two recipients, the exchange of both donors for both recipients is not blocked. Since $m\leq5$, there are thus exactly two donors and three recipients. In particular, $m=5$.

\emph{The six sets.} Let $a$ and $b$ be the donors with $v_a=-\alpha$ and $v_b=-\beta$, where $\alpha\geq\beta>0$. Fix a recipient~$x$, and let $y$ and $z$ be the other two recipients. We consider upper contour sets that block two exchanges.
\begin{itemize}
\item The exchange of $a$ for $x$ is blocked by an upper contour set that contains $a$ but not~$x$, and hence not~$b$. Hence, $v_y+v_z\geq\alpha$, or equivalently $v_x\leq\beta$, since the recipients have total mass $\alpha+\beta$.
\item The exchange of $a$ and $b$ for $y$ and $z$ is blocked by an upper contour set that contains more of $a$ and $b$ than of $y$ and~$z$. It cannot contain both donors since it would then contain all recipients. Hence, it contains exactly one donor and neither $y$ nor~$z$. Since only $x$ can offset this donor, $v_x\geq\beta$.
\end{itemize}
Consequently, every recipient has mass~$\beta$ and $\alpha=2\beta$, as in \Cref{ex:separation} up to scale and sign. Hence, the first blocking set is $\{a,y,z\}$ and the second one is $\{b,x\}$. Varying $x$, we obtain six pairwise incomparable sets. Since the upper contour sets of each voter form a chain, $n\geq6$.
\end{proof}

\end{document}